\documentclass{aa}
\usepackage{graphicx}
\usepackage{amsmath}	
\usepackage{amssymb}	
\usepackage[utf8]{inputenc}
\usepackage{relsize}
\usepackage{txfonts}
\usepackage{placeins}
\usepackage[colorlinks=true,linkcolor=blue,allcolors=blue]{hyperref}%
\usepackage[english]{cleveref}
\usepackage{rotating}
\usepackage{balance}
\usepackage{needspace}
\usepackage{xcolor}
\usepackage{multirow}
\usepackage{makecell} 
\usepackage{threeparttable}
\usepackage{tabularx}
\usepackage{dblfloatfix}

\newcommand{\Msun}{M$_\odot$}

\newcommand{\rcut}{r_{\rm cut}}
\newcommand{\magarcsq}{$\mathrm{mag\,arcsec^{-2}}$}

\begin{document}

\title{Direct fitting of IFU datacubes by orbit-superposition models: application to early-type galaxies}

\author{Ling Zhu\inst{1}\thanks{lzhu@shao.ac.cn}, Hanyuan Zhang\inst{2}, Jes\'us Falc\'on-Barroso\inst{3,4}, Yuchen Ding\inst{5}, Ryan Leaman\inst{6}, Tao Qiu\inst{1}, Glenn van de Ven\inst{6} 
       }
   \institute{
$^{1}$ Shanghai Astronomical Observatory, Chinese Academy of Sciences, 80 Nandan Road, Shanghai 200030, China \\
$^{2}$ Max-Planck-Institut f{\"u}r Astronomie, K{\"o}nigstuhl 17, D-69117 Heidelberg, Germany\\
$^{3}$ Instituto de Astrof\'isica de Canarias, Calle Via L\'{a}ctea s/n, 38200 La Laguna, Tenerife, Spain \\
$^{4}$ Depto. Astrof\'isica, Universidad de La Laguna, Calle Astrof\'isico Francisco S\'{a}nchez s/n, 38206 La Laguna, Tenerife, Spain \\
$^{5}$ Astrophysics Research Institute, Liverpool John Moores University, 146 Brownlow Hill, Liverpool L3 5RF, UK\\
$^{6}$ Department of Astrophysics, University of Vienna, Türkenschanzstraße 17, 1180 Wien, Austria
}

\titlerunning{Direct fitting of IFU datacubes by orbit-superposition models}
\authorrunning{Zhu et al.} 

\date{Received \today}

\abstract
   {IFU observations deliver a 3D datacube. We present POS3D: a novel approach fitting the full 3D datacube simultaneously with a population-orbit superposition method. The model produces similar quality fits to the spectra as the traditional pPXF method, but leverages the tightly linked stellar population and kinematic spatial distributions.
We apply the technique to eleven early-type galaxies in the Fornax cluster observed with MUSE as part of the Fornax3D project, and demonstrate its power in uncovering chemo-dynamical structures and assembly signatures. We decompose each galaxy into a cold disk, a dynamically hot and spatially compact bulge, a hot inner stellar halo more extended than the bulge, and a warm component. Across these eleven Fornax early-type galaxies, we find evidence for two distinct formation pathways. 
In the eight massive systems, the structures follow a clear buildup sequence: bulge stars are predominantly old and metal-rich, suggesting rapid early star formation and metal enrichment consistent with short gas depletion times; disks are comparatively younger and the most metal-rich, in line with continued in-situ mass growth; whereas the hot inner stellar halos are significantly more metal-poor and more alpha-enhanced, pointing to a merger-driven origin either accreted from satellite galaxies or from dynamical heating of the earliest in-situ populations. By contrast, the three lower-mass galaxies show more prolonged star formation in both bulges and disks with similar chemical enrichment, lack evidence for prompt bulge formation.
   }

\keywords{galaxies: elliptical and lenticular, cD --
          galaxies: kinematics and dynamics --
          galaxies: stellar population --
          methods: data analysis}

\maketitle

\section{Introduction}
Galactic structures (e.g., bulges, disks, bars)—composed of various stellar populations moving along distinct orbits—can be viewed as a fossil record of a galaxy’s assembly history. In the Milky Way (MW), mapping the full chemo-dynamical distribution of millions of stars has largely revealed how its different components formed and evolved \citep{Bland-Hawthorn2016}, as well as its merger history \citep{Helmi2020}. The MW therefore serves as a key benchmark for studying galaxy formation across cosmic time. Yet, it remains the only galaxy in which we can resolve individual stars and measure their full 6D phase-space information.

For most nearby galaxies, we observe the light of collections of stars integrated along the line of sight. The integral field unit (IFU) instruments provide a spectrum for every spatial pixel across an entire galaxy, increasing the amount of information we can extract from its stellar component. Over the past decades, IFU surveys such as ATLAS3d \citep{Cappellari2011}, CALIFA \citep{Sanchez2012}, MaNGA \citep{Bundy2015}, and SAMI \citep{Croom2021} have delivered IFU observations for tens of thousands of galaxies. Meanwhile, IFU instruments like MUSE on the VLT have greatly improved data quality.

Typically, IFU data cubes undergo several reduction steps to first provide a single spectrum at each location, after which stellar kinematics and stellar populations are inferred through spectral fitting techniques. Most of the full-spectral fitting codes, including pPXF \citep{Cappellari2004,Cappellari2017} and STARLIGHT \citep{Cid2005MNRAS.358..363C}, typically assume that the stellar populations and kinematics are largely independent of each other and the spectra at different positions are independent of one another.

These stellar kinematic and stellar population maps have also traditionally been used independently to investigate different properties of galaxies.
Stellar kinematic maps reveal complicated kinematic substructures in galaxies \citep{cappellari2016} and provide strong constraints on the underlying distribution of stellar orbits. By using kinematic maps from IFU observations and modeling them with the orbit-superposition Schwarzschild method, orbital distributions have been reconstructed for several hundred nearby galaxies \citep{zhu2018, Jin2020, Santucci2020}. Speeding up of the code with GPU makes it possible for even larger number of galaxies \citep{Zhang2026arXiv260700117Z}. This makes it possible to directly compare observed and simulated galaxy structures and to quantify their formation histories with the aid of simulations \citep{Xu2019, Zhang2025A&A...699A.320Z}. 

In parallel, stellar populations derived from full-spectral fitting trace the chemical signatures imprinted within galactic structures \citep{Mcdermid2015MNRAS.448.3484M, Scott2017MNRAS.472.2833S, Li2018}. Especially for edge-on galaxies, the assembly histories of distinct components can be inferred from their stellar population properties with high-quality MUSE data \citep{Pinna2019, Pinna2019b, Martig2021}. Stellar population studies also contribute to evaluating a galaxy’s accretion history, though they are more sensitive to minor mergers \citep{Boecker2020, Davison2021}.

Combining stellar kinematics with stellar populations is essential for extragalactic archaeology \citep{vdv2025ARA&A..63..259V}, and work in this area has progressed along two main paths. One approach aims to link stellar populations and kinematics during full-spectral fitting, enabling distinct populations to be assigned to different kinematic components or underlying morphological structures, such as bulges and discs \citep{Coccato2018MNRAS.477.1958C, Johnston2013MNRAS.428.1296J, Tabor2017MNRAS.466.2024T, Oh2020MNRAS.495.4638O, Shetty2020ApJ...901..101S} and counter-rotating discs \citep{Coccato2011MNRAS.412L.113C, Bao2024MNRAS.528.2643B}. In modified versions of the public pPXF code \citep{Cappellari2017}, it is possible to fit multiple components with different kinematics and stellar population properties.

In an alternative approach, stellar ages and metallicities are linked to dynamical models—such as M2M \citep{Portail2017MNRAS.470.1233P, Blana2018MNRAS.481.3210B} and orbit-superposition \citep{Long2018RAA....18..145L, poci2019, zhu2020}—to reproduce the age and metallicity maps obtained from pPXF fits. The chemo-dynamical components revealed with the population–orbit superposition technique have made it possible to quantify the merger mass and epoch of ancient major merger events in nearby galaxies \citep{Zhu2022aA&A...660A..20Z, zhu2025A&A...698A.195Z}. This approach has been used for Fornax galaxies to investigate disc evolution \citep{Ding2023A&A...672A..84D} and age-dispersion relation \citep{Poci2021}, and for a large CALIFA sample to examine disc and bulge stellar ages separately \citep{Jin2024A&A...681A..95J}. It has also been further extended to barred galaxies \citep{Jin2025A&A...704A.262J, Jin2026arXiv260700497J}.

In the full-spectral fitting approaches described above, spectra over the 2D observational plane are analyzed independently. For a real galaxy, however, we expect the stellar populations and stellar kinematics to exhibit spatial coherence. To address this, a 3D full-spectral fitting technique—the Projected Nesterov Kaczmarz Reconstruction method (PNKR) \citep{Hinterer2022arXiv220603925H}—was developed to fit the full 3D spectra directly while enforcing spatial smoothness between neighboring spectra. In addition, a version of the Bayes-LOSVD \citep{Falcon2021} software has been adapted to incorporate spatial correlations. Both methods provide improved recovery of the intrinsic kinematics and stellar populations by suppressing noise \citep{Jethwa2026A&A...710A.135J}.

In this work, we outline an population-orbit superposition approach to fit the full 3D IFU datacube (POS3D) - jointly constraining the spatially connected stellar populations and kinematics in the observed galaxy.
In this framework, stellar orbits are assigned single-stellar-population (SSP) spectral templates drawn from the sMILES library \citep{Knowles2021MNRAS.504.2286K, Knowles2023MNRAS.523.3450K}. The model then produces a spectrum at every spatial location by summing the contributions from all orbits, where each orbit contributes its SSP spectrum convolved with its line-of-sight velocity distribution. 
The stellar orbits enforce a self-consistent spatial connectivity between the stellar populations and kinematics across the datacube, constrained by the spectral information and total gravitational potential.
Unlike the earlier approach of the population-orbit superposition method \citep{zhu2020} that fitted the mean age and metallicity maps derived from pPXF, here we fit the full 3D spectra directly, thus fully utilising the strength and shape of the absorption lines across large number of spatial pixels to link the kinematics and stellar populations.

In this paper we apply this new approach POS3D to eleven Fornax cluster galaxies observed with MUSE and demonstrate how this permits recovery of highly detailed characterization of the stellar component, and quantitative constraints on their assembly histories.
The paper is structured as follows. Section~\ref{S:data} presents the data, Section~\ref{S:method} details the method, and Section~\ref{S:FCC167} uses FCC167 to illustrate how internal chemo-dynamical structures can be recovered. We then show the results for the full sample in Section~\ref{S:result}, discuss their implications in Section~\ref{S:discussion}, and summarize our conclusions in Section~\ref{S:summary}.

\section{Sample and data}
\label{S:data}

We use the spectroscopic IFU observations from the Fornax3D survey \citep{sarzi2018}. With MUSE on the VLT, Fornax3D observed all 23 ETGs and 10 LTGs within the cluster virial radius down to 25 \magarcsq\, in the $B$ band. MUSE provides a $1\times 1$ $\mathrm{arcmin}^2$ field of view with 0.2 arcsec $\mathrm{pixel}^{-1}$ sampling. The spectral coverage spans 4650 $\AA$ to 9300$ \AA$, with a resolution of FWHM$_{7000\AA}=2.5\ \AA$. Twenty-eight galaxies were observed with multiple MUSE pointings, and for 20 galaxies, the data reach at least $2R_\mathrm{e}$.

To prepare for the model, we spatially bin adjacent spectra to a target signal-to-noise ratio (S/N) using Voronoi binning \citep{cappellari2003} over 4750–5500 \AA. We set the target S/N = 100 or 200 for the brighter galaxies covered by more than one MUSE pointing, and S/N = 60 or 40 for the remaining systems. This yields the number of bins $N_{\rm bin}\sim 100$ to $\sim 300$ per galaxy, corresponding to spatial resolutions from $\sim 100$ pc in the central regions to $\sim 1$ kpc in the faint outskirts. These binned spectra over 4750–5500 \AA\, across the 2D observational plane will be fitted by our model directly.

All 15 ETGs in the Fornax cluster are observed by the Fornax3D project; we exclude the central galaxy and three low mass satellite galaxies, but include the 
 eleven satellite galaxies with stellar masses above $10^{9.5}\,M_{\odot}$ in this paper. Most of them are early-type galaxies, except FCC179 and FCC290. In this work, we exclude the late-type galaxies with significant dust extinction or young stellar populations to avoid additional complexities.

\begin{figure*}[t]
   \includegraphics[width=\textwidth]{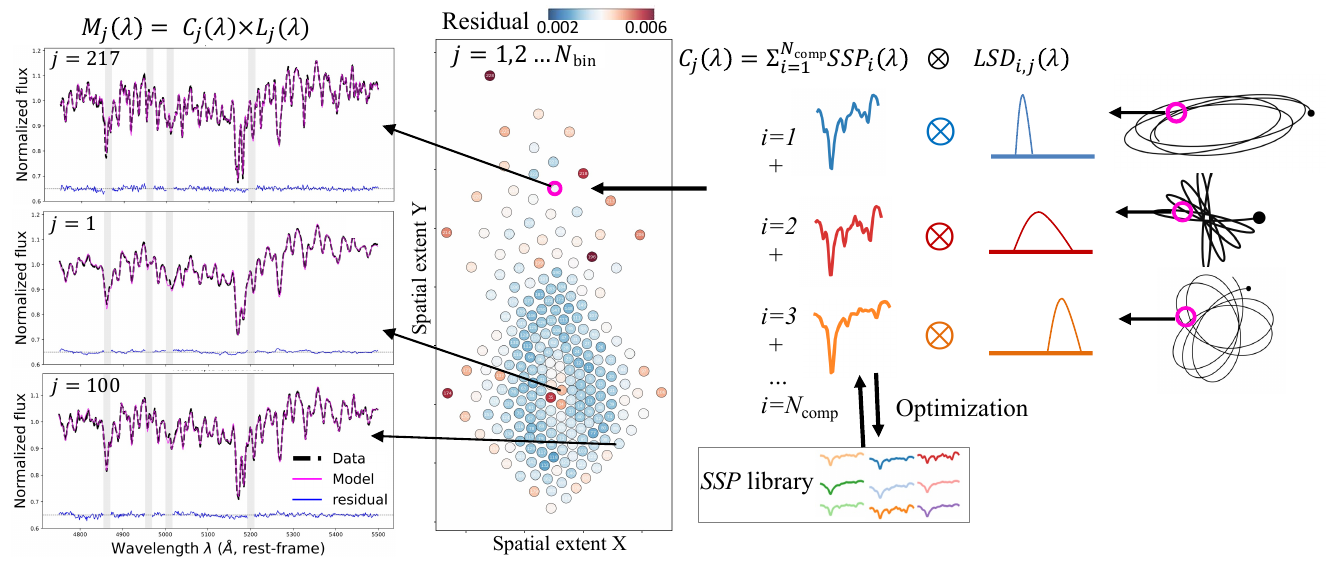}
   \caption{3D spectral-fitting method. We begin with a best-fitting orbit-superposition model whose orbital weights are obtained by fitting the observed kinematic maps. The individual orbits are then grouped into about $N_{\rm comp} \sim 200$ bundles by collecting orbits with similar radius $r$ and circularity $\lambda_z$. In each spatial bin $j$, every orbital bundle $i$ contributes flux described by a line-of-sight velocity distribution ${\rm LSD}_{i,j}(\lambda)$. We assign to each orbital bundle a single stellar population template spectrum, ${\rm SSP}_i(\lambda)$, taken from the sMILES library. By convolving ${\rm SSP}_i(\lambda)$ with ${\rm LSD}_{i,j}(\lambda)$ and summing over all orbital bundles, and further include a multiplicative Legendre-polynomial continuum $L_j(\lambda)$, we obtain the predicted spectrum in each spatial bin $M_j(\lambda)$. By optimizing the SSP template assigned to each orbital bundle, we fit all spectra across the 2D spatial plane simultaneously with a single global model. All spectra of FCC167 in the X-Y plane is shown in the middle panel with model residual of each spectrum $r_j$ indicated by the color, on the left, we show a comparison between data and model for three randomly selected spectra; the model reproduces the observed spectra well in all bins.}
   \label{fig:method}
\end{figure*}

\section{Method}
\label{S:method}
We adopt a two-step approach to build a model that fits the 3D spectra. First, we construct an orbit-superposition model that matches the surface-density distribution and the kinematic measurements. After fixing the orbit weights from this stage, we then fit the 3D spectra by associating SSP templates with the orbits. By optimising the templates assigned to each orbit, we can reproduce all spectra across the 2D observational plane in a single, simultaneous fit.

In principle, the orbit weights and the SSP templates could be solved for at the same time since the spectra contain the kinematic information needed to constrain the orbit weights. However, we retain the two-step procedure here for simplicity and to limit potential degeneracies; the good agreement in the shapes of the absorption lines in the final fit confirms the consistency of the kinematics used to determine the orbit weights in the first step.

\subsection{Orbit-superposition method}
The orbit-superposition method for all the galaxies has been published in \cite{Ding2023A&A...672A..84D}. Here, we directly take the best-fitting model of each galaxy and briefly introduce how the model was constructed. 

The major steps in constructing an orbit-superposition model include:(1) construction of a model for gravitational potential, (2) calculation of an orbit library in the gravitational potential, and (3) fitting to the luminosity density and kinematic maps by weighting the orbits.
The gravitational potential is assumed to be generated by the stellar mass plus the dark matter halo. Also, a central black hole of $10^{8}$\,\Msun\, is added, although it remains unresolved by the kinematic data and does not affect the results. 

To obtain the stellar mass distribution, we first fitted the $r$-band image from the Fornax Deep Survey (FDS, \citet{venhola2018}) using a Multiple Gaussian Expansion (MGE) model \citep{Cappellari2002}. 
Then, by adopting a set of viewing angles ($\vartheta, \psi, \phi$), we de-projected a triaxial MGE model that represents the intrinsic stellar luminosity density. 
Finally, by multiplying by a constant stellar mass-to-light ratio $M/L_r$, we arrived at the intrinsic stellar mass distribution. 
The three viewing angles relate directly to three axis ratios $(p,q,u)$ describing the intrinsic shape \citep{vdB2008}, which we leave as three free parameters. Moderate triaxiality is allowed in the model.

The dark matter halo is assumed to be spherical throughout, with a NFW \citep{nfw1997} radial profile that has one free parameter: the halo (virial) mass $M_{200}$, defined as the total mass enclosed within the virial radius $r_{200}$, where the average density is 200 times the critical density. The concentration $c$, defined as the ratio between the dark matter virial radius and the dark matter scale radius, is fixed by a simulation predicted $M_{\rm 200}-c$ relation \citep{Dutton:2014xda}.
In total, there are five free so-called hyper-parameters: $M/L_r$, $p$, $q$, $u$, and $M_{200}$.

For each set of hyper-parameters, tens of thousands of orbits are calculated in the corresponding gravitational potential. 
The weights of the orbits in the resulting orbit library were then determined by simultaneously fitting the orbit-superposition model to the intrinsic and projected luminosity density and stellar kinematic maps. The stellar kinematic maps were derived by applying the standard pPXF full-spectral fitting \citep{Cappellari2004, Cappellari2017} over 4750–5500 \AA\, by the Fornax3D team \citep{Sarzi2018A&A...616A.121S}. This produced high-quality maps of the mean stellar velocity $V$, velocity dispersion $\sigma$, and the higher-order velocity moments described by the Gauss–Hermite (GH) coefficients $h_3$ and $h_4$ \citep{Gerhard1993, Rix1997}. 

We calculate hundreds of models with a different collection of hyper-parameters. 
Once we have explored the hyper-parameter space, we find the best-fitting model. The best fitting models are consistent with those found by \cite{Ding2023A&A...672A..84D} in similar analysis.

\begin{figure}[t]
   \includegraphics[width=9cm]{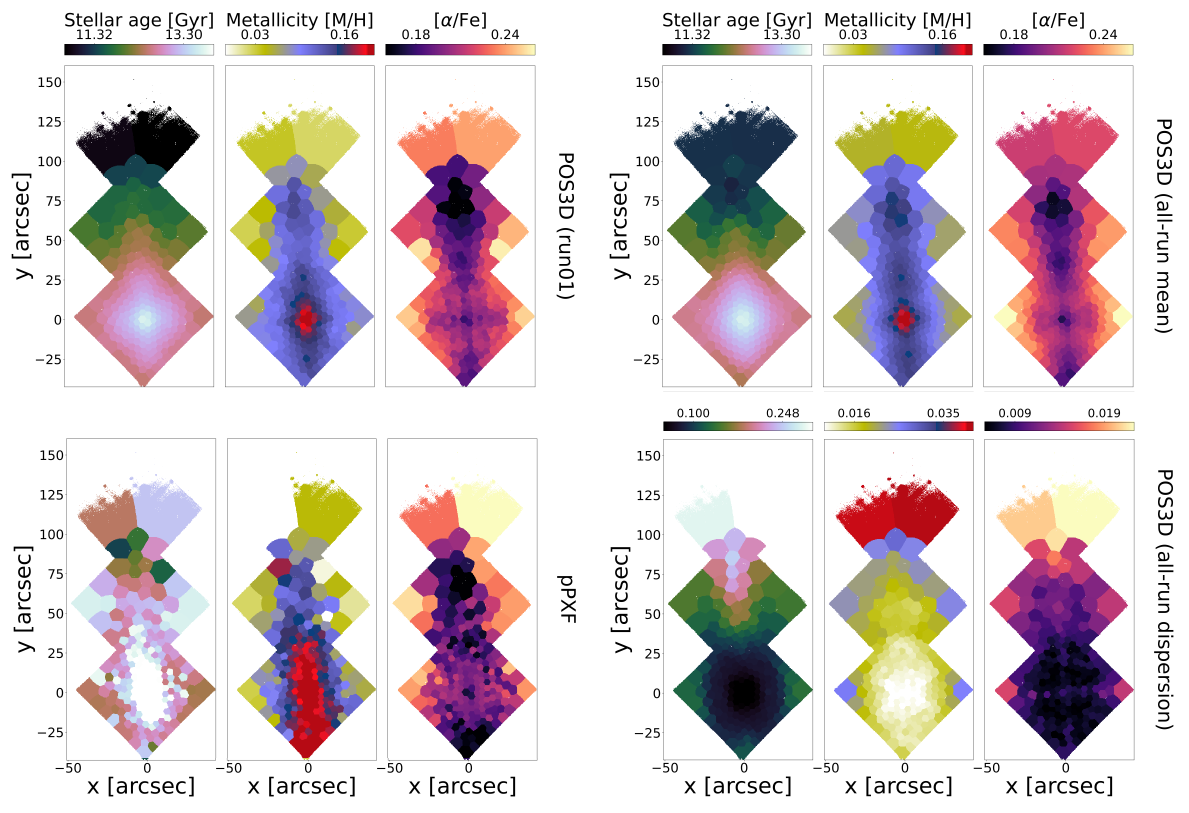}
   \caption{Comparison of the age, metallicity, and $\alpha$-abundance maps in the 2D spatial plane between our model and a standard pPXF fit for FCC167. The left two rows show the maps from one of our model runs and the pPXF-derived maps; the right show the average maps from our 50 model runs, and the standard deviation across the 50 runs, which we adopt as the error maps. The 2D distributions of age, metallicity, and $\alpha$-abundance produced by our model are in qualitative agreement with those inferred from the pPXF analysis. Corresponding figures for the remaining galaxies are provided in the Appendix.}
   \label{fig:pPXF_comp}
\end{figure}

\begin{figure}[t]
   \includegraphics[width=7cm]{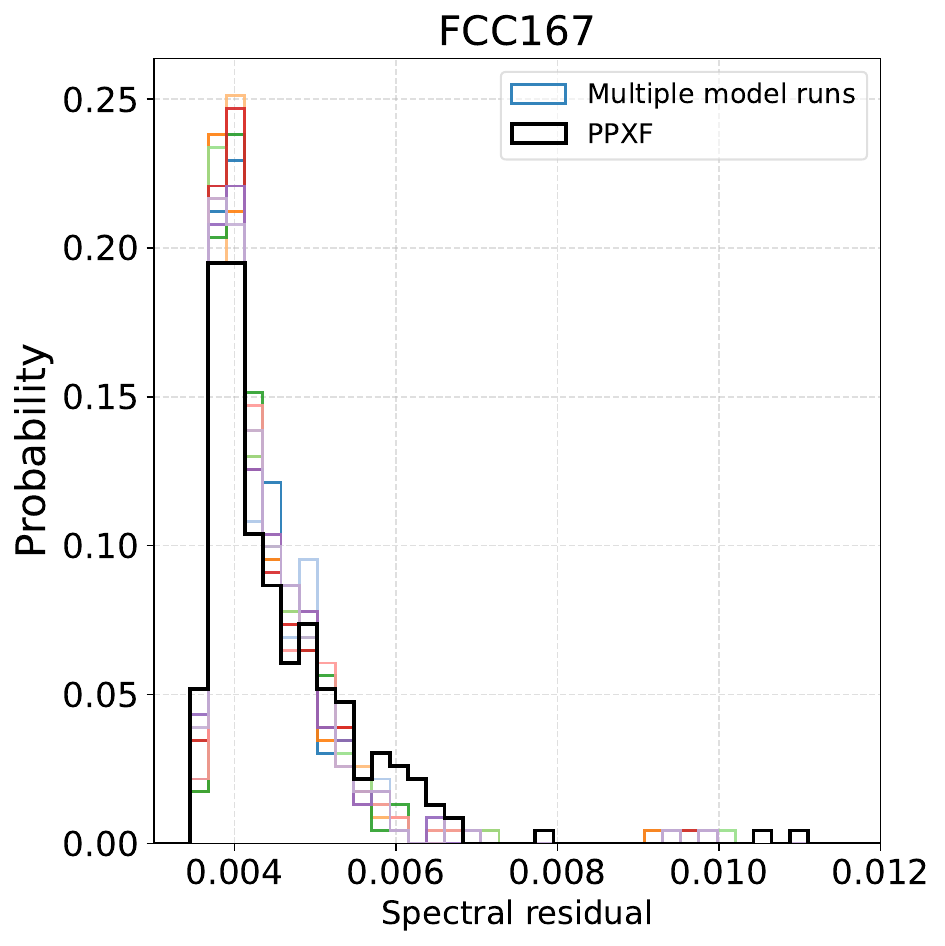}
   \caption{The residual distribution of the spectra fitting in all spatial bins for FCC167. The black histogram presents the fitting residual of pPXF fitting, the colored are 10 different runs of our model, although we have created 50 model runs, only the first 10 runs are shown for clarity. The residual from our model is similar to the pPXF fitting. Similar figures for all the galaxies is included in the appendix. }
   \label{fig:residual_comp}
\end{figure}

\subsection{Fitting 3D spectra}
For each galaxy, starting from the best-fitting orbit-superposition model, we proceed to a second step in which we fit the spectra. We characterize stellar orbits using their circularity $\lambda_z$, defined as the angular momentum about the short axis normalized by the maximum value for a circular orbit, and the time-averaged radius $r$, which is proportional to the orbital energy. The galaxy’s stellar orbit distribution is then expressed as the probability density of orbits in this phase space.
We group the tens of thousands of orbits into about $N_{\rm comp} \sim 300$ bundles following the previous population-orbit superposition method \citep{zhu2020}; orbits with radius ($r$) and angular momentum ($\lambda_z$) are placed into common bundles, and all bundles will gain a similar level of orbit weights.

Here we broadly introduce how the fitting will be performed with the orbital bundles, the detailed mathematical equations are included in the Appendix. As shown in Fig.~\ref{fig:method}, each orbital bundle $i$ contributes to a given spatial bin $j$ through the particles accumulated along the line of sight, with a velocity distribution ${\rm LSD}_{i,j}(v)$ that can be equivalently expressed as ${\rm LSD}_{i,j}(\lambda)$ which will broaden the spectrum. We assume that stars within the same orbital bundle share a similar stellar population, and we therefore assign to each bundle a template spectrum drawn from a single stellar population library ${\rm SSP}_i(\lambda)$. Convolving the template ${\rm SSP}_i(\lambda)$ with ${\rm LSD}_{i,j}(\lambda)$ and summing the contributions from all orbital bundles then yields the model spectrum in spatial bin $j$:
\begin{equation}
    C_j(\lambda) = \sum_{i=1}^{N_{\rm comp}}{\rm SSP}_i(\lambda) \otimes {\rm LSD}_{i,j}(\lambda)
\end{equation}
where j = 1,2,3...$N_{\rm bin}$, where $N_{\rm bin}$ is the total number of spectra after the Voronoi binning in section~\ref{S:data}. We further include a multiplicative Legendre-polynomial continuum:
\begin{equation}
    M_j(\lambda) = C_j(\lambda) \times L_j(\lambda),
\end{equation}
where $L_j(\lambda)$ is allowed to vary independently in each spatial bin $j$. 

Because the orbital bundles contribute to all spatial bins, this procedure produces a global prediction of the spectra across the full 2D spatial field (see Fig.~\ref{fig:method}). Considering that the systematic velocity of the galaxy (redshift) may not be perfectly subtracted before the model, we allow a global velocity offset $dv = c \delta(ln \lambda)$ between the data and the model, where $c$ is the speed of light. 

The following parameters are optimized in an alternating sequence to achieve the fit between data and model:
\begin{enumerate}
   \item a global velocity offset $dv$,
   \item the coefficients of the Legendre-polynomial continuum, $L_j(\lambda)$ for j = 1,2,3...$N_{\rm bin}$,
   \item the discrete SSP template assigned to each orbital bundle, ${\rm SSP}_i(\lambda)$ for i = 1,2, 3, ...$N_{\rm comp}$. 
\end{enumerate}

For each fixed velocity offset $dv$ and Legendre-polynomial continuum $L_j(\lambda)$, we perform several rounds of SPP template optimisation for all the orbital bundles; we call each round of optimisation a sweep. During each sweep, we apply a coordinate-descent update that adjusts one bundle’s template at a time while holding the remaining bundles unchanged; the orbital bundles are assessed and updated sequentially until each has been processed once. We then run multiple outer iterations that update $dv$ and $L_j(\lambda)$, interleaved with several template sweeps until the fit converges. In practice, three outer iterations with three template sweeps in each iteration result in good convergence. During the template optimization, templates are chosen based on the high-pass residuals between the model prediction and the observed spectra, enhancing the matching to the absorption lines while minimizing effects of the continuum. 

Here we adopt the SSP templates from the sMILES library \citep{Knowles2021MNRAS.504.2286K, Knowles2023MNRAS.523.3450K}. We adopt a model assuming a unimodal initial mass function with a logarithmic slope of $\Gamma = 1.3$. It comprises 2650 SSP spectra covering stellar ages from 0.03 to 14 Gyr on 53 grid points, metallicities [M/H] between -1.79 and 0.26 on 10 grid points, and [$\alpha$/Fe] abundance ratios ranging from -0.2 to 0.6 on 5 grid points. The SSP templates are normalized with a global scaling factor with their relative flux kept; our results are thus should be understood as mass-weighted.

We updated the orbit bundle's template sequentially, one by one. The order of the orbital bundles that are processed can, in principle, affect the outcome. To reduce the risk of converging to a local minimum, we rerun the model for each galaxy several times with different random seeds for sorting the orbit bundles. The scatter between seven runs is adopted as an estimate of the model uncertainty. We perform 50 model runs with random sorting for all the galaxies in this paper. Although a test with 10 model runs shows similar error bars to those obtained with 50 runs.

In Fig.~\ref{fig:method}, we show the best-fitting model spectra plotted on top of the data. The residuals, defined as $r_j = \overline{|M_{j}(\lambda) - D_{j}(\lambda)|}$ averaged over the wavelength range adopted for fitting, are small for all spatial bins $j$, where $M_{j}(\lambda)$ denotes the model prediction and $D_{j}(\lambda)$ the observed spectrum, both of which are normalised with the median flux equaling unity. We randomly selected three example spectra, shown on the far left, where the model reproduces the data very well. Note that the model naturally captures the shapes of the absorption lines because we convolved the template with the LSD profile predicted by the orbital bundles, which are constrained by the stellar kinematic maps. The close agreement in the absorption-line shapes, therefore, confirms the internal consistency of the model with respect to the stellar kinematics.

\begin{figure*}[t]
   \includegraphics[width=0.95\textwidth]{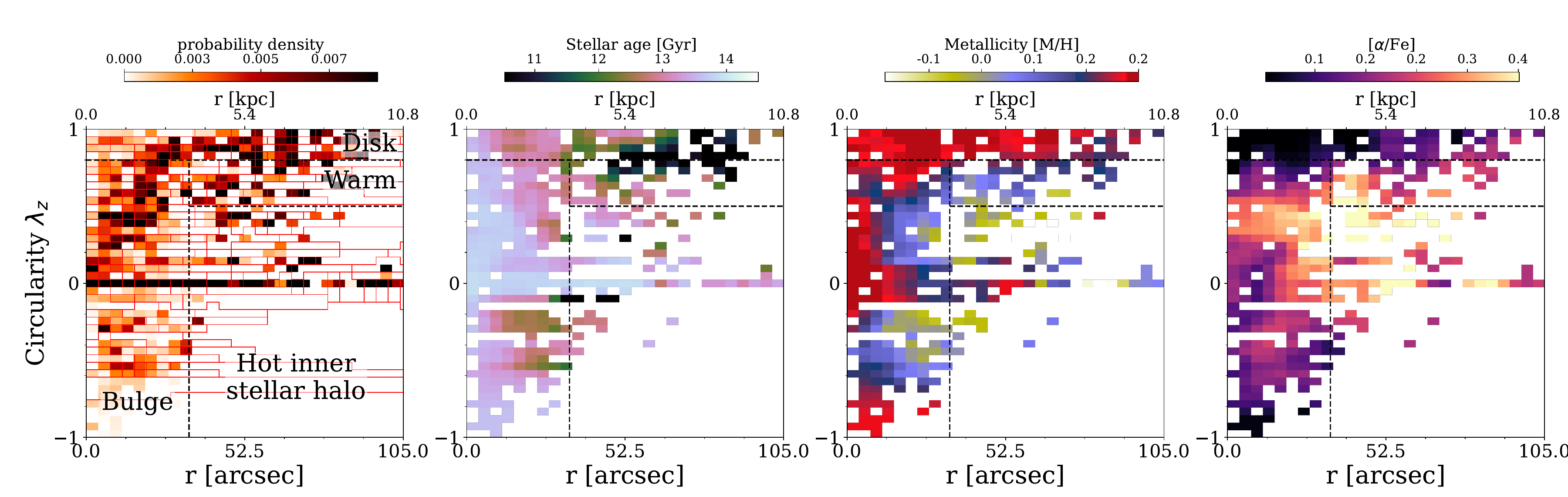}
   \caption{The stellar orbital and population distribution in the phase-space of radius $r$ vs. Circularity $\lambda_z$ for FCC167.
            The four panels show,
            from left to right, the probability density,
            stellar age, metallicity
            $[{\rm Fe}/{\rm H}]$, and alpha abundance [$\alpha$/Fe]. The
            bottom horizontal axis is radius in arcsecs and the top
            horizontal axis gives the same radius in kpc. The red polygons trace the boundary for the orbital that has been grouped into the same bundle. The colour
            scale of each panel is given by the horizontal colour bar at the
            top of the panel.}
   \label{fig:lz_r_ageZ}
\end{figure*}

\begin{figure*}[t]
   \includegraphics[width=\textwidth]{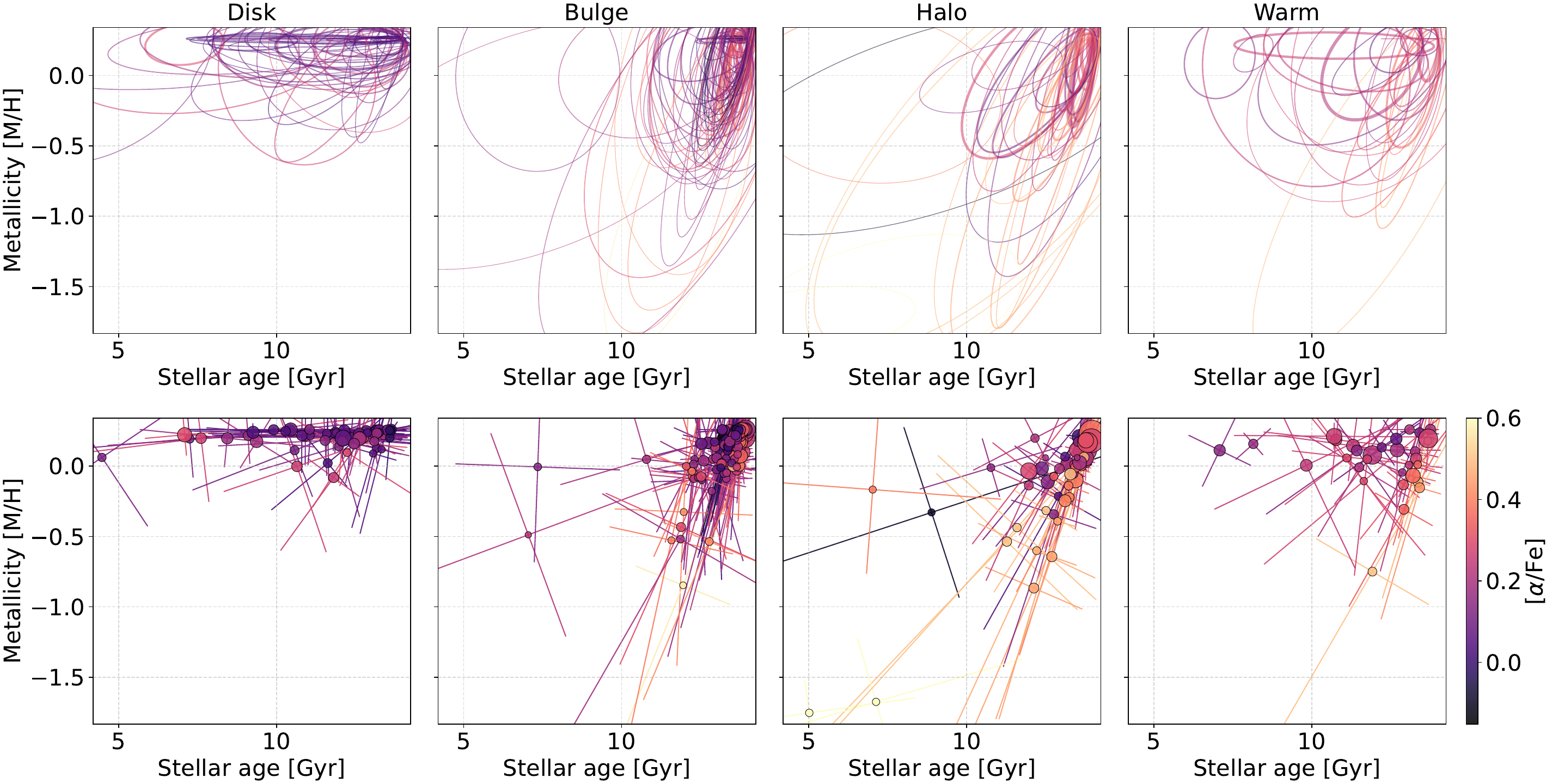}
   \caption{Stellar populations of the four dynamical components of FCC167, shown from left to right as the disk, bulge, halo, and warm component. In the top panel, each ellipse represent the $1\sigma$ confidence region of one orbital bundle in the age-metallicity space colored by [$\alpha$/Fe], e.g., $68\%$ of the results from the 50 runs located within the ellipse. The ellipses are inclined illustrating the age and metallicity degeneracy, especially for the old stars.
   In the bottom, each dot represents the mean value of one orbital component, with its size scaled with its weight, the error bars are the major and minor axes of the ellipse in the middle panel.}
   \label{fig:age_met_alpha_4comp}
\end{figure*}

\begin{figure}[t]
   \includegraphics[width=8.5cm]{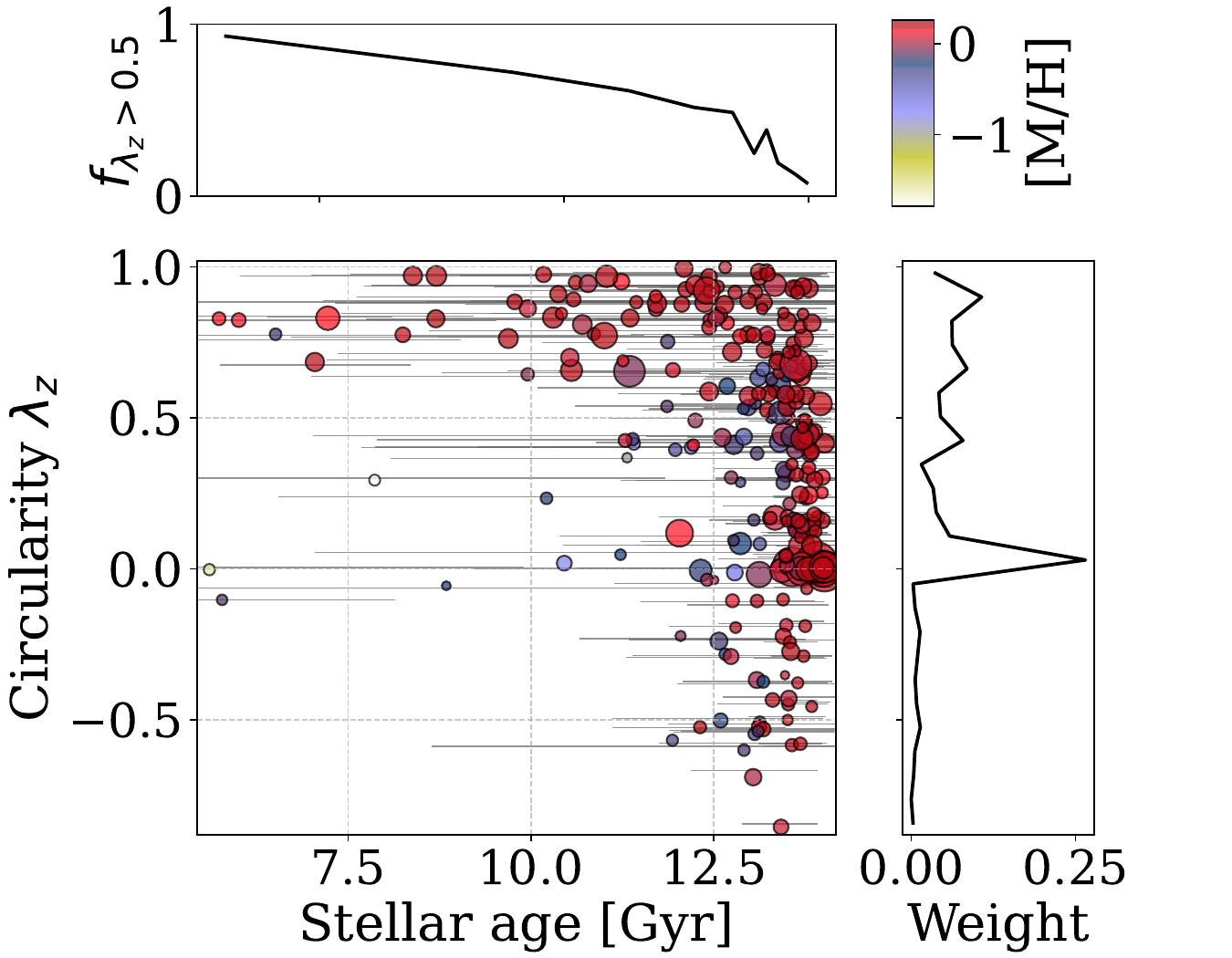}
   \caption{\textbf{Stellar age versus orbital circularity color-coded by metallicity [M/H]}. The right panel show the circularity $\lambda_z$ distribution of all the orbits, the top panel show the fraction of orbits with $\lambda_z>0.5$ as a function of stellar age.}
   \label{fig:age_lz}
\end{figure}

\subsection{A comparison with pPXF}
We compare the results from our model with those of a standard
pPXF fit applied to the same spectra and using the same SSP sMILES library.

For each spatial bin, we reconstruct the mean age, metallicity,
and alpha abundance by combining the contribution from different orbital bundles
according to their final assigned templates. We have performed 50 runs of the model with random order seeds for the orbital component; here, we calculate the average and the standard deviation of the 50 model runs. In Fig.~\ref{fig:pPXF_comp}, we compare the maps from one of our models runs with
those obtained from the pPXF fits for FCC167, as well as the mean and deviation of the 50 runs. Such comparisons for all the other galaxies are included in the Appendix.

Our two-dimensional distributions are broadly consistent with the pPXF results.
Some level of discrepancy is expected; because pPXF fits each spectrum
independently; it has maximal flexibility to reproduce the data and therefore
is likely to extract the most detailed information, though at the cost of
potentially more fluctuations in the resulting maps (see Fig.~\ref{fig:pPXF_comp}), especially when the
spectral S/N is modest. It's not that it is difficult to get a good fit with pPXF, but that there are degenerate solutions all of which might produce similar residuals, but which offer different and potentially un-physical solutions.

In contrast, our method fits all spectra simultaneously. Spectra at different
positions are linked through the underlying orbital structure, and, crucially,
the SSP templates are convolved with the stellar kinematics (LSD). As a
consequence, our inferred stellar population distributions are effectively
regularized in both space and kinematics. This reduced freedom raises a
potential concern that the regularization might be too strong and could bias
the results. 

For FCC167, our model has fit the data at a similar level of precision to that of pPXF, as shown in Fig.~\ref{fig:residual_comp}.  We defined the residuals for each spectrum as $r_j = \overline{|M_{j}(\lambda) - D_{j}(\lambda)|}$ averaged over the wavelength range adopted for fitting when both the model and data are normalised to have a median flux of one unit. The residual distribution of all spatial bins from our model runs is similar to that of pPXF. Similar figures for all the other galaxies are included in the Appendix. The overall agreement between our maps and those from pPXF, particularly the comparable level of residuals, indicates that our modelling performs
satisfactorily.

\section{FCC167 as a showcase}
\label{S:FCC167}
The main advantage of our model is that the spatial connectivity enforced by the dynamical structure of the galaxy, results in far less degenerate stellar population solutions. We are thus able to study the chemo-dynamical structures of the galaxy, in a hopefully un-biased way. Compared to the previous population-orbit model, which directly fitted the mean age and metallicity \textit{maps} obtained from pPXF fitting, we expect the stellar population of the orbital components to be better constrained with the full 3D spectral fit, for the aforementioned reasons. Here, we illustrate the internal chemo-dynamical structure using FCC167 as a showcase. This galaxy has been well studied, including constraints on age and metallicity, with the previous map-based population orbit superposition model. We now take the opportunity to compare the results from the two methods. 

Following previous studies, we characterise each stellar orbit with two main properties \citep{Zhu2018a}: the time-averaged radius, $r$, which represents the extent of the orbit, and the circularity, $\lambda_z = J_z/J_{\rm max} (E)$, which represents the angular momentum of the orbit around the minor $z$-axis normalised by the maximum of a circular orbit with the same binding energy $E$.
Whereas $|\lambda_z| \sim 1$ represents dynamically-cold orbits dominated by regular rotation,  
$\lambda_z \sim 0$ represents dynamically-hot orbits, which are dominated by radial random motions or long axis tubes with regular rotation around the long axis.
Negative values $\lambda_z<0$ refer to orbits that counter-rotate with respect to the net (prograde) rotation. 

The first panel of Figure~\ref{fig:lz_r_ageZ} presents the resulting stellar orbit distributions of NGC\,1380 from the best-fitting orbit-superposition model, as probability-density distributions $p(r, \lambda_z)$ in the phase space of $r$ versus $\lambda_z$. The following panels colour the orbit distributions by age $t(r, \lambda_z)$, metallicity $[\rm M/H](r, \lambda_z)$, and alpha abundance $[\alpha/\rm Fe](r, \lambda_z)$ in the same phase space.

Based on the stellar orbit distribution, we separate each galaxy into four stellar components: 
\begin{itemize}
\item disc ($\lambda_z>0.8$), 
\item bulge ($\lambda_z<0.8$, $r <\rcut$), 
\item warm ($0.5<\lambda_z<0.8$, $r > \rcut$), 
\item hot inner stellar halo ($\lambda_z < 0.5$, $r>\rcut$).
\end{itemize}
Note that the hot inner stellar halo is defined in relatively inner regions of the galaxy, which is not the same as the outer faint halo; we will refer to it as the halo for short in the following analysis. The separation of halo and bulge are based on probability density and metallicity distribution of the hot orbits, which we will discuss in detail in section~\ref{SS:rcut}.

In Fig.~\ref{fig:age_met_alpha_4comp}, we present the stellar-population properties of the orbital bundles belonging to the disc, bulge, halo, and warm component of FCC167. For each bundle, we use the 50 model runs to derive its distribution in age, metallicity, and $\alpha$-abundance. To assess the uncertainties and parameter degeneracies, we display, for each orbital bundle, an ellipse in the age–metallicity plane that encloses $68\%$ of the outcomes from the 50 runs. The fact that most ellipses are inclined indicates a degeneracy between age and metallicity. We therefore adopt the ellipse’s orthogonal major and minor axes as error bars in age–metallicity space, so that the degeneracy information is retained.

The four dynamical components obviously have different stellar populations; their chemical and dynamical properties are well coupled. The system is globally old, but there are relatively young stars in the disc, which is also the most metal-rich and alpha-poor component; the bulge is old and relatively metal-poor and alpha-rich compared to the disc. While the halo contains some of the most metal-poor and alpha-rich stars, it is most likely that it was accreted from smaller systems \citep{Boecker2020}. The Warm component is a mixture of disc and possibly accreted stars.

In Fig.~\ref{fig:age_lz}, we further show the stellar age versus the circularity of all the orbital components, which indicates that almost all the dynamically warm and hot orbits ($\lambda_z\lesssim 0.7$) are older than 10.0 Gyr, while a dynamically cold disc continued assembling after that. This is consistent with the previous model of this galaxy derived by fitting the age and metallicity maps, supporting the major conclusion of the merger history of this galaxy \citep{zhu2022b}.

\section{Result}
\label{S:result}
\begin{figure}[t]
   \includegraphics[width=8.5cm]{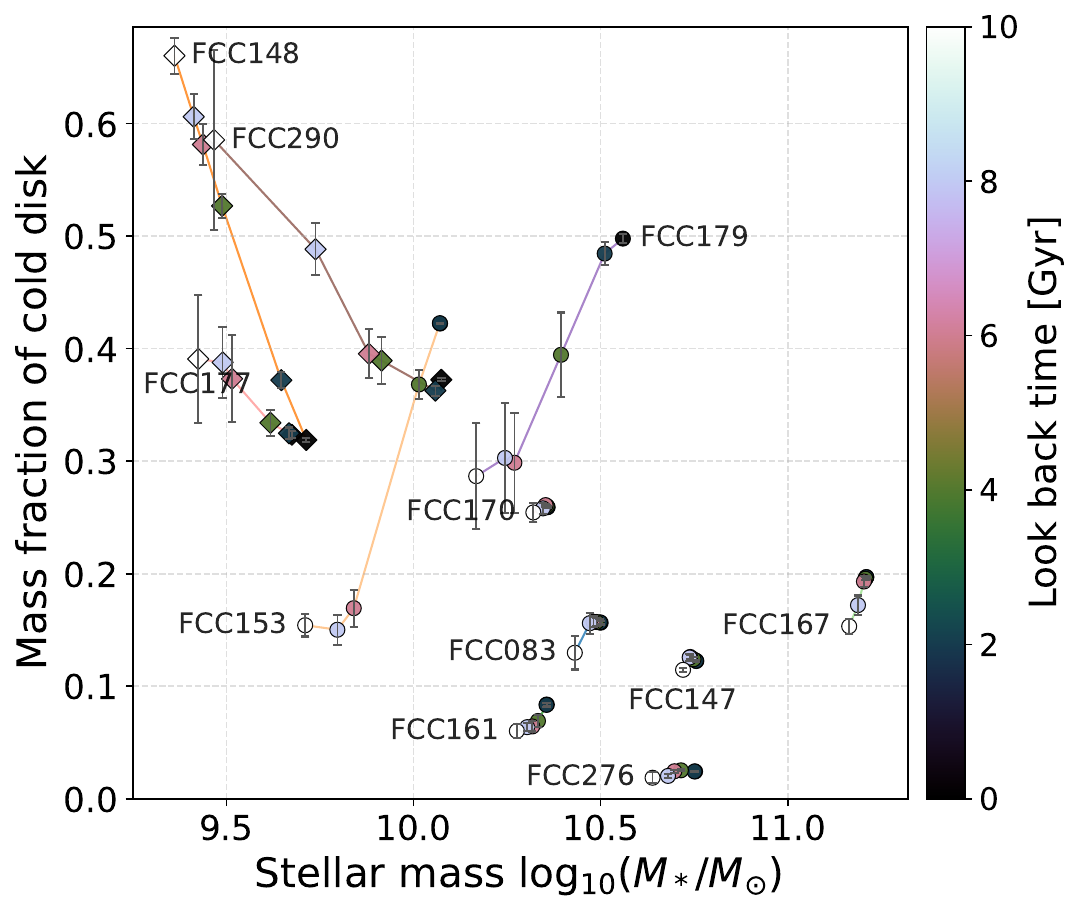}
   \caption{Evolutionary tracks of the galaxies in the stellar mass–disk fraction plane.
   The six connected points trace each galaxy at $z=0$ to its progenitors at lookback times $t = 2, 4, 6, 8, 10$~Gyr; color encodes lookback time. Error bars show the scatter among the 50 model runs for each galaxy. The eight massive galaxies show increasing disk fraction with increasing stellar mass (circles; denoted as group~A) in the following analysis. The three least massive galaxies---FCC177, FCC148, and FCC290---show decreasing disk fraction with increasing stellar mass (diamonds; denoted as group~B).
   }
   \label{fig:mass_lz_agecut}
\end{figure}

\begin{figure*}[t]
   \includegraphics[width=\textwidth]{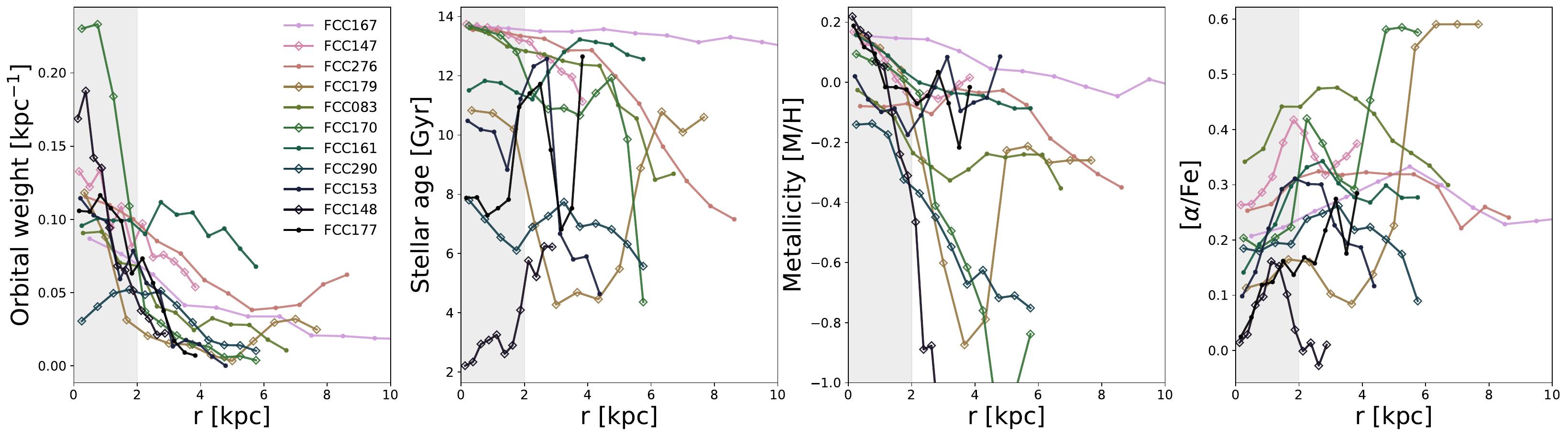}
   \caption{The transition from bulge to hot inner stellar halo: the profiles of the dynamically hot orbits ($\lambda_z < 0.5$). The four panels from left to right are the probability density, stellar age, metallicity, and $\alpha$ abundance profile of the stellar orbits as a function of radius. Each curve represent one galaxy with increasing stellar mass from black to pink. We separate the bulge and inner stellar halo at $r_{\rm cut}=2$ kpc, except for the three massive ones FCC167, FCC147, and FCC276, which we adopt $r_{\rm cut}=3.5$ kpc.
   }
   \label{fig:hot}
\end{figure*}

\begin{figure*}[t]
   \includegraphics[width=\columnwidth]{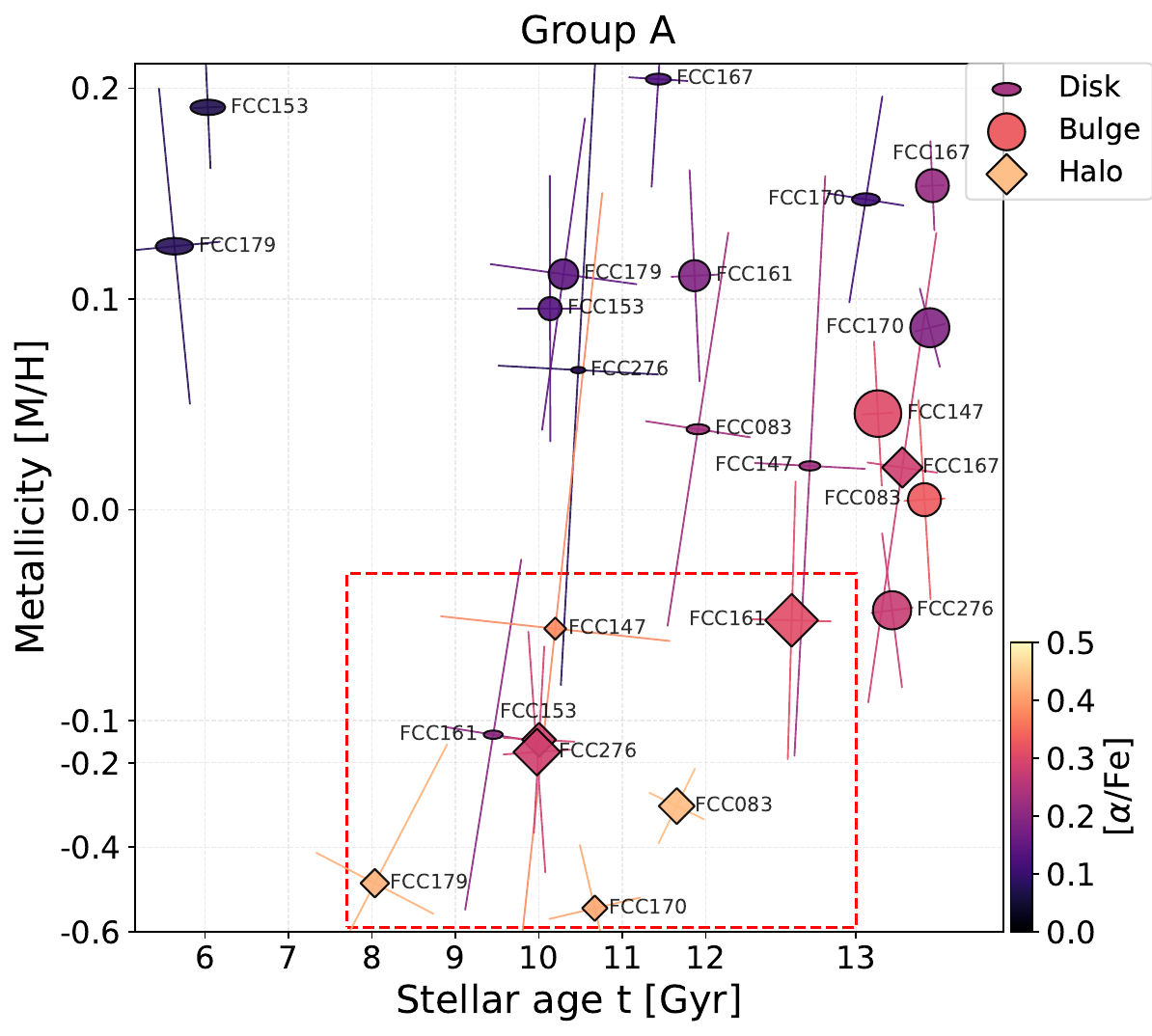}\includegraphics[width=\columnwidth]{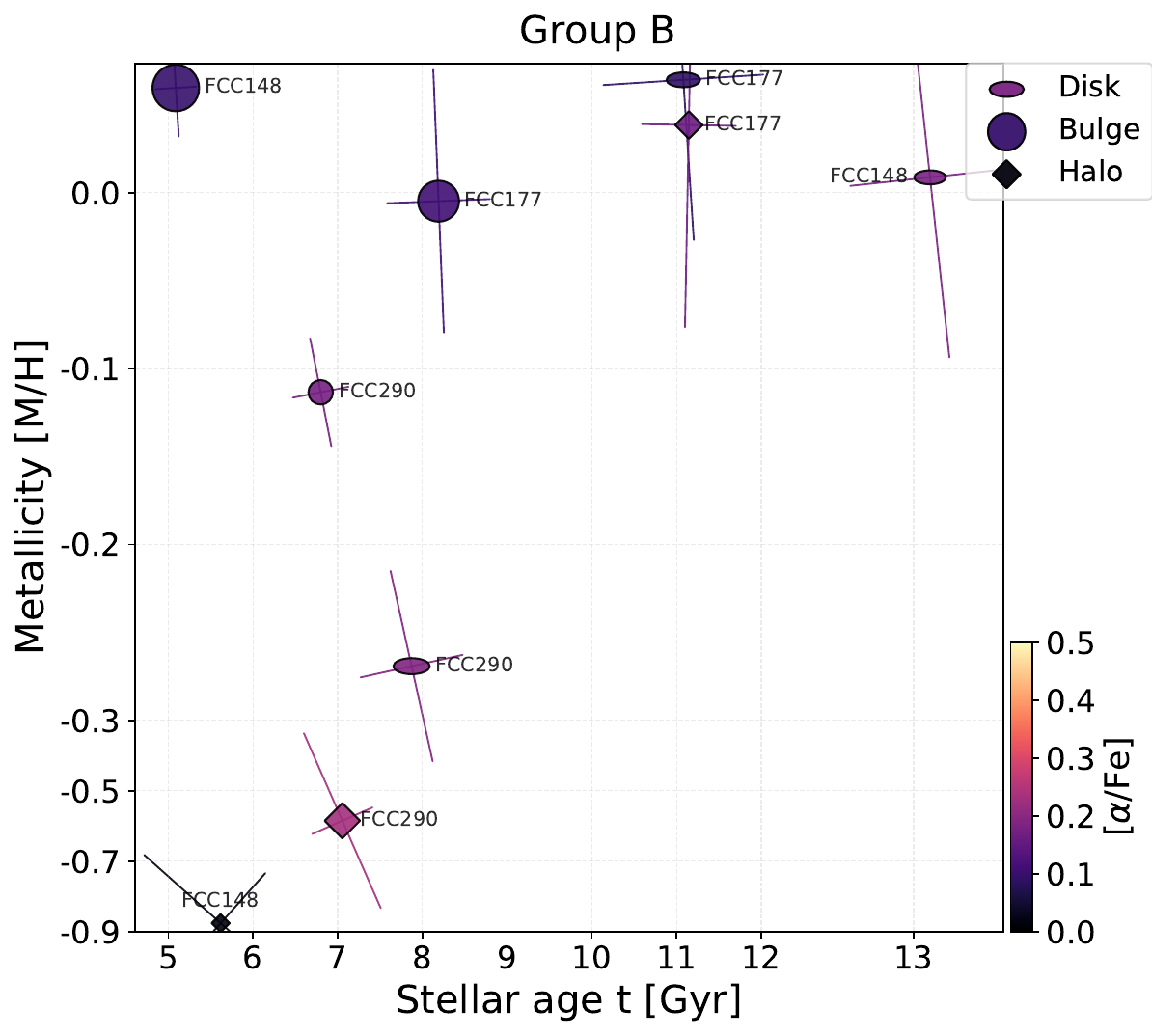}
   \caption{Stellar populations of the three dynamical components—disk, bulge, and halo—are shown for all eleven galaxies, with the eight group A galaxies on the left and the three group B galaxies on the right. The warm component is a mixture, which we do not shown here to keep the figure clean. Each point corresponds to the mean age and metallicity of a given component in a given galaxy, and is color-coded by its $\alpha$- abundance. The size of each symbol scales with the orbital-weight fraction of that component. Error bars indicate the scatter between different model runs. Galaxy names are placed next to their respective symbols. The axes are scaled in certain ranges to improve the readability of all galaxies. 
For group A, the galaxy structures align with the standard formation picture: disks are typically young and metal-rich; bulges are older, comparatively metal-poor, and more $\alpha$-enhanced than their disks; halos are the most metal-poor and $\alpha$-rich (located in the red box), consistent with contribution of stars with ex-situ origin. In contrast, group B galaxies do not exhibit such systematic trends among their disks, bulges, and halos, suggesting markedly different formation paths.
           }
   \label{fig:single_panel_group1}
\end{figure*}

In this section we turn to the full sample of eleven early type Fornax cluster galaxies observed with MUSE, applying our 3D spectral fitting methodology to study their assembly history.

\subsection{Evolution of the global galaxy structural properties}
To study the growth of structure using the wealth of chemo-dynamical information or model provides, we reconstruct the galaxy progenitors by selecting all stars with ages ($t$) older than a given threshold. Specifically, we take the cold-disc mass fraction ($\lambda_z>0.8$) as a representation of the galaxy's in-situ mass growth.
we rebuild progenitors at different epochs/lookback times using cuts of $t>10, 8, 6, 4, 2, 0$ Gyr. For each galaxy, at each lookback time, we compute the total stellar mass and the cold-disc fraction.

Figure~\ref{fig:mass_lz_agecut} presents the evolution in disc fraction as a function of total stellar mass. As mass increases, FCC 179 and FCC 153 behave as representative cases where their cold-disc fractions rise gradually. The other massive ETGs in the sample exhibit low disc fractions, but they nonetheless show an increase over time; we assign these galaxies to group A in the following analysis. In contrast, the three low-mass galaxies—FCC 177, FCC 148, and FCC 290—show declining cold-disc fractions over time, indicating markedly different evolutionary pathways in their overall structural properties; we assign them to group B.

\subsection{The chemical properties of different dynamical structures}
Following the orbital-based decomposition outlined in Section~\ref{S:FCC167}, we separate each galaxy into disk, bulge, hot inner stellar halo, and warm components. We then carry out a statistical analysis of their chemical properties and discuss what these imply for their formation histories.

\subsubsection{Separation of the bulge and hot inner stellar halo}
\label{SS:rcut}

We divide the dynamically hot component into a compact bulge and a more extended hot inner stellar halo, separated at a radius $r_{\rm cut}$. Figure~\ref{fig:hot} presents the radial profiles of the probability density, stellar age, metallicity [M/H], and [$\alpha$/Fe] for dynamically hot orbits of all eleven galaxies. These hot orbits are strongly centrally concentrated, featuring a sharp decline in density followed by a comparatively flat outer tail, along with a corresponding metallicity decrease from the inner to the outer regions.

Cosmological hydrodynamical simulations such as TNG50 \citep{Nelson2019, Pillepich2019} show that radially extended hot orbit density and metallicity profiles are a good indicator of merger history \citep{Zhu2022aA&A...660A..20Z}.  Systems that underwent more massive mergers typically have a larger fraction of stars and higher metallicities in the tail, whereas the inner regions tend to show similar density and metallicity even across different merger histories \citep{Zhu2022aA&A...660A..20Z}. In the simulations, the transition radius is typically $\sim$3.5 kpc for galaxies with $M_* \gtrsim 10^{10.6}$\Msun, being smaller ($\sim$2 kpc) for lower-mass systems.  

In our sample of eleven galaxies, most display a clear drop in the probability density at $\sim 2$ kpc. We adopt $r_{\rm cut}=2$ kpc for most cases, but use $r_{\rm cut}=3.5$ kpc for the three most massive galaxies—FCC167, FCC147, and FCC276—following \citep{zhu2022b}. Four galaxies exhibit a comparatively prominent density tail: FCC161, FCC147, FCC276, and FCC167. We note, however, that FCC147 has limited spatial coverage and therefore does not capture the full extent of the hot inner-halo tail.

Figure~\ref{fig:hot} also shows the stellar age and $\alpha$-abundance profiles of the hot orbits. The inner bulges across these eleven galaxies cover a wide range of ages: the lowest-mass galaxies host much younger inner bulges; yet, their extended tails can be older. In addition, $\alpha$ abundance generally increases with radius relative to the compact inner bulge.

\subsubsection{The merger origin of the hot inner stellar halo}
 With the separation of four components determined, we calculate the average age $t$, metallicity [M/H], and alpha abundance [$\alpha$/Fe] of each component from the orbital bundles belonging to this component. We averaged the age linearly, but [M/H] and [$\alpha$/Fe] logarithmically. Averaging [M/H] and [$\alpha$/Fe] linearly will lead to similar results but with some quantitative difference (see Appendix).
 
In Fig.~\ref{fig:single_panel_group1}, we show the averaged stellar population of the disc, bulge, and hot inner stellar halo components for all the galaxies, separated into group A and group B. The warm component is a mixture with properties between the disc and halo; we do not show it here for brevity. 

In group A, the chemical properties of the three dynamical structures are well separated, and they follow a clear buildup sequence. The bulges are mainly old yet fairly metal-rich, in line with rapid in-situ star formation and rapid chemical enrichment in the early times. The discs are relatively younger and represent the most metal-rich, alpha-poor components, consistent with continuous in-situ formation. Most halos are substantially more metal-poor and alpha-enhanced than their bulges. As we understood from simulations \citep{Zhu2022aA&A...660A..20Z}, the hot inner stellar halo defined here is a product of mergers, they could be partly accreted from the satellite galaxies and partly formed early in-situ but induced to the inner halo regions by mergers \citep{Zhu2022aA&A...660A..20Z}. The chemical abundance we obtained here supports this scenario.

While the eleven galaxies studied span a range of stellar masses, they also exhibit a spread in metallicity within each structural component. Being the most massive galaxies here, the hot inner stellar halo of FCC 167 is more metal-rich than the others; it is even richer in metals than the bulges of FCC 276 and FCC 083; however, it is still much more metal-poor than its own bulges. Despite the high mass, another reason is that the hot inner stellar halo of FCC 167 may originate from massive mergers \citep{Zhu2022aA&A...660A..20Z}, rather than from minor mergers. 

We have placed three lower mass galaxies, FCC 148, FCC 177, and FCC 290, in a separate group B. All of their structures are generally young and alpha-poor; the bulges are not significantly older than other components. FCC 290 and FCC 148 still show a very metal-poor hot inner stellar halo, while FCC 177 does not. Note that their orbital fractions of the hot inner stellar halos are very small, which might introduce further uncertainties.

\begin{figure*}[t]
   \includegraphics[width=18cm]{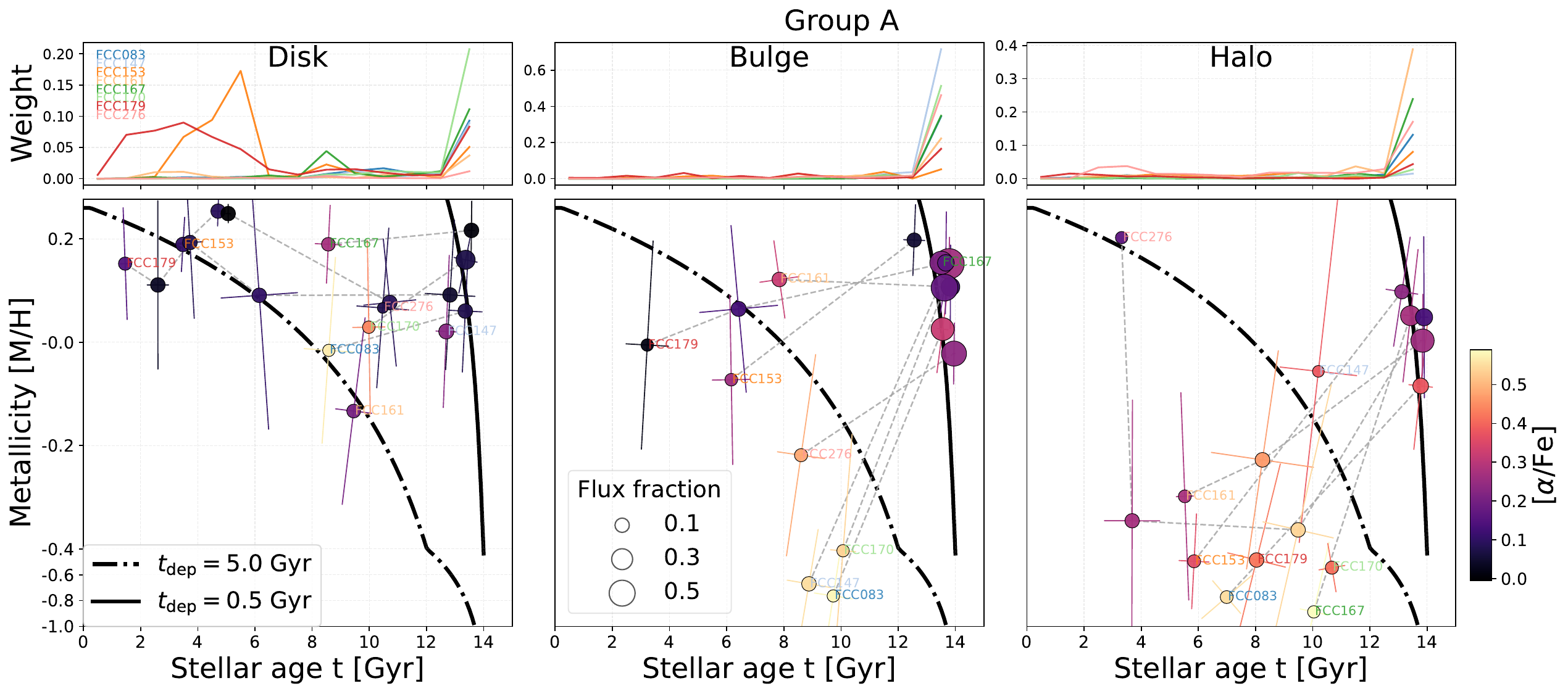}
   \caption{The chemical enrichment and formation histories of the disk, bulge, and halo for galaxies in group A.  
We bin the orbital bundles by stellar age, treating each component separately. For each component, we plot the mean metallicity [M/H] as a function of stellar age, with points color-coded by alpha abundance [$\alpha$/Fe]. Points belonging to the same galaxy are connected by lines, and the symbol size scales with the orbital weight of each age bin; error bars indicate the uncertainties from the repeated model runs. The black curves represent age-metallicity relation predicated by a toy model, for gas depletion timescales of $t_{\rm dep} = 0.5$ and $5.0$ Gyr, as indicated.  
The top panels display the stellar age distribution of each component. }
   \label{fig:tracks_group1}
\end{figure*}

\subsubsection{Metal-enrichment of the disk and bulge}

\begin{figure*}[t]
  \includegraphics[width=18cm]{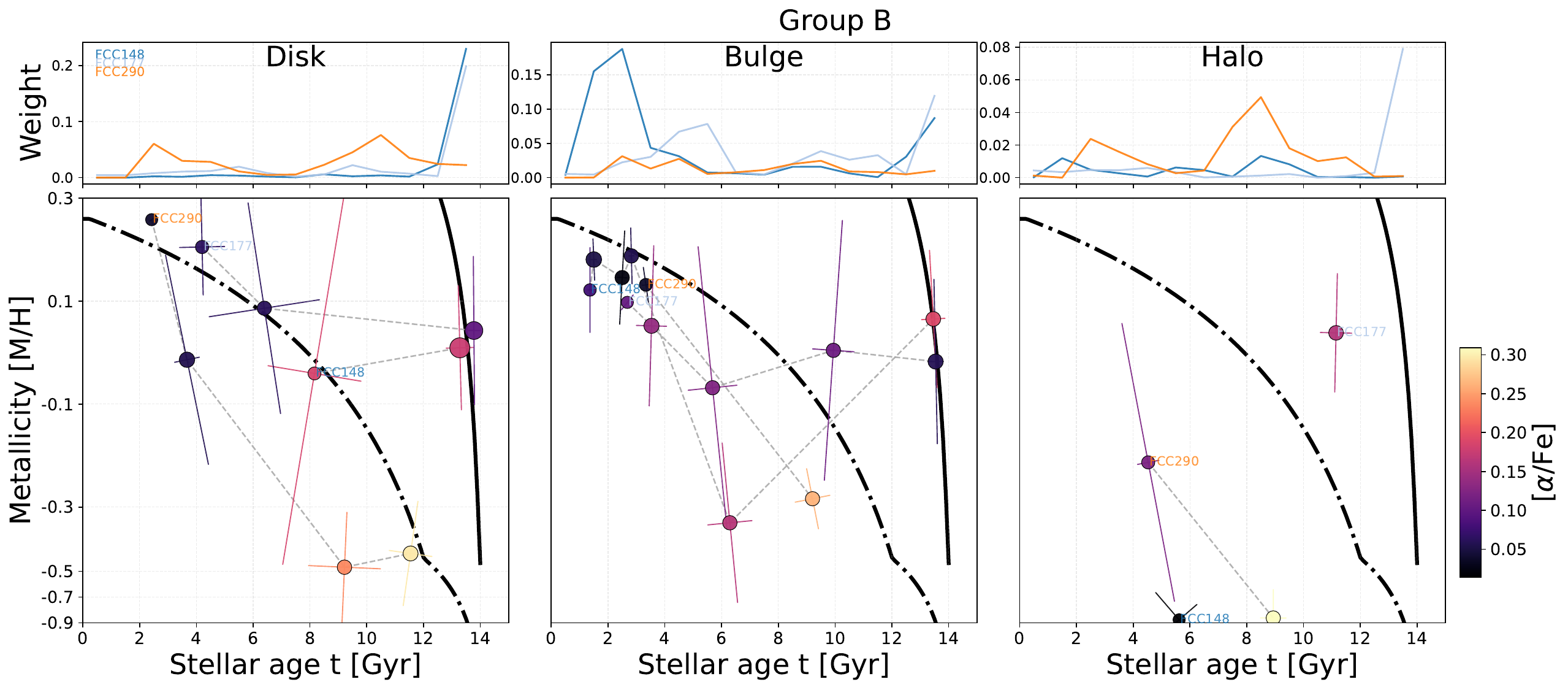}
   \caption{Similar to Fig.~\ref{fig:tracks_group1}, but for the three galaxies classified in group B. }
   \label{fig:tracks_group2}
\end{figure*}

To further track the chemical enrichment histories of each component, we divide the stars into a few bins by stellar age $t$ and calculate the metallicity [M/H] and alpha abundance [$\alpha$/Fe] for stars in each age bin. We show the chemical enrichment histories of the disc, bulge, and halo of the eight group A galaxies in Fig.~\ref{fig:tracks_group1} and the three group B galaxies in Fig.~\ref{fig:tracks_group2}. 

We use an age-metallicity relation (AMR) predicted by a toy model to guide our understanding of the results:
\begin{equation}
{\rm [M/H]} = \log_{10}\big( \frac{t_{\rm H}-t}{t_{\rm dep} + 10^a(t_{\rm H}-t)} \big),
\end{equation}
where $t_{\rm H} = 14.2$ Gyr is the age of the universe, $t_{\rm dep}$ is the gas depletion time, and $t$ is the stellar age.
The AMR was derived by combining the binomial chemical evolution model of \citet{Oey2000} assuming a constant star formation rate and the metallicity-metallicity dispersion relation $\sigma(Z)^2 = 10^{a + b \log_{10}(Z)}$ taking $a = -0.689$ and $b = 2$ \citep{Leaman2012}. The details of the toy model were derived in \citet{zhu2020}; we overlay the model prediction with gas depletion times of 0.5 and 5 Gyr, respectively.

The choice of gas depletion time in the chemical enrichment tracks represents a general paramterization of how efficient the gas-star-metal enrichment efficiency is \citep[e.g.,][]{OConnor2026arXiv261034883O}. Other parameterizations done directly in terms of galaxy mass are possible \citep[e.g.,][]{Boecker2020}, however we note that long depletion times which are characteristic of continual star formation in outer regions of disks, are similar to the type of star formation and chemical enrichment efficiency seen in low mass dwarfs \citep{Leroy2008AJ....136.2782L, Hunter2012AJ....144..134H}. So in this sense, the stars lie below the AMR with $t_{\rm dep} =5$ Gyr in Fig.~\ref{fig:tracks_group1} are likely for an extended, very low intensity enrichment in galaxies with long SFHs, and/or something accreted from a lower mass galaxy.

For most galaxies in group A, star formation in the disc lasts for a relatively long time, with a slow, continued increase in metallicity in line with gas depletion times of a few Gyr. By contrast, most stars in the bulge are very old but also metal-rich, although the metals are not as rich as those in the disc; the bulge built up quickly in early epochs, producing rapid metal enrichment consistent with short gas depletion timescales. There is a minor fraction of metal-poor and $\alpha$-rich stars in the bulge lie below AMR with $t_{\rm dep} =5$ Gyr, like the majority of halo stars; stars from massive mergers could also settle down into the very inner regions of galaxies and contribute to the bulge. At the same time, there are some stars in the inner halo with similar chemical properties with the majority of the bulge; stars formed in the bulge could also be partly induced to the inner halo by mergers.
Group A galaxies broadly support a picture in which the bulge forms early and the disc is added later, even when mergers are taken into account. 

For galaxies in group B, however, both discs and bulges are comparatively young and show recent star formation. Their stellar populations undergo gradual metallicity growth, again consistent with depletion times of a few Gyr. They lack an old, quickly formed, and enriched bulge component. The three group B systems are also the least massive ETGs in our sample ($M_* \lesssim 10^{10}$ \Msun). Their late-time bulge star formation may be connected to both their smaller mass \citep{Zhang2025A&A...699A.320Z} and the cluster environment, where gas can be driven into the central regions and ignite star formation as the galaxies fall into the cluster.

\section{Discussion}
\label{S:discussion}
\subsection{Advantages of the method}

Compared to the standard pPXF method, we linked spectra from different spatial locations through the underlying stellar orbits. Moreover, the stellar populations are strongly linked to the stellar kinematics (i.e., the orbit structures). This enables us to infer the stellar populations associated with distinct kinematic components, which is difficult to obtain using pPXF alone.

In practice, we fit essentially the same data as pPXF, but with substantially fewer degrees of freedom. As in the earlier orbit-superposition framework \citep{zhu2020}, we retain the assumption that stars on similar orbits host similar stellar populations; equivalently, we impose spatial regularization through the underlying orbits. Our model uses roughly 200 free parameters to fit all spectra simultaneously, whereas pPXF requires a similar number of free parameters for each individual spectrum. Nevertheless, as illustrated in Fig.~\ref{fig:residual_comp}, our model has been able to fit the spectra at a similar level of goodness as pPXF, with 1/100 of its free parameters. At this point, the spatial regularization we apply with the orbits does not strongly bias the fitting and is a reasonable assumption.

In the earlier orbit-superposition model \citep{zhu2020}, each orbital bundle was assigned an age and a metallicity and then matched to the corresponding age and metallicity maps obtained from pPXF fits. In that approach, the model is constrained only by the pPXF-derived mean age and metallicity at each spatial position, meaning that the star-formation-history information contained in the full spectra is somehow lost. Given this limited set of constraints, fitting age and metallicity separately can yield nonphysical age–metallicity pairings for the orbital bundles. This issue is especially severe for face-on galaxies, where multiple structural components overlap along the line of sight. To enforce more reasonable age–metallicity combinations, \citet{zhu2020} introduced a toy-model age–metallicity relation. In the present work, we address this limitation by attaching SSP templates to the orbital bundles and fitting the full spectra directly. This removes the additional step of first deriving age and metallicity maps from pPXF. More importantly, using the full spectral information to constrain the orbital-bundle stellar populations naturally leads to physically reasonable combinations of age, metallicity, and $\alpha$ abundance.

\subsection{Caveats of the method}

In building the whole model, we still use a two-step process by first determining the orbit weights by fitting the model to the stellar kinematic maps, and then we fit the spectra to derive information about the stellar populations by optimising the SSP templates. 
The stellar kinematic maps were derived from a standard pPXF fitting by assuming all stellar populations have the same kinematics, which is obviously not true. In the second step, we convolve different stellar populations with different stellar kinematics (predicted by orbital structures), which is different from the assumption of same kinematics for all populations.
However, in the end, the full spectra are well-fitted; the absorption line shapes are well matched for all eleven ETGs, suggesting the kinematics from the first step are not strongly biassed.

It is difficult to separate different components from the full spectrum fitting unless their kinematic difference are extreme, such as counter-rotating discs with different stellar populations \citep{Bao2024MNRAS.528.2643B, Coccato2011MNRAS.412L.113C}. In such conditions, the kinematics derived from pPXF might be more biased and will cause inconsistencies in our final fitting; this needs to be tested further. 

We focus on mostly ETGs and omitted dust in the current model. This has to be implemented further for the general use of all types of galaxies. We may take advantage of global fitting; it will be interesting to test the ability of the model to predict the spectra in heavily dust-affected regions. 

\section{Summary}
\label{S:summary}
We introduced a novel approach fitting the full 3D IFU datacube simultaneously with a
population-orbit superposition method (POS3D). We assign SSP template spectra to orbit bundles of an orbit-superposition model, fitting all spectra across the observational field simultaneously to derive the stellar populations of the galaxy. In this framework, the spectra at different positions of a galaxy are naturally connected by the orbits, and the stellar kinematics and stellar populations are strongly linked. We demonstrated that the method reproduces the observed spectra at a level comparable to standard pPXF fitting while enforcing global consistency by linking all spatial bins through the orbital model.

We applied the method to eleven early-type satellite galaxies in the Fornax cluster, observed with MUSE. This enables us to study the chemo-dynamical structures of the galaxies in great detail. In this paper, we decomposed each galaxy into four dynamical components: a cold disc, a compact dynamically-hot bulge, a hot inner stellar halo, and a warm component. Within these eleven galaxies, we already show evidence that low- and high mass galaxies experienced different structure formation paths.

\begin{itemize}
    \item The eight massive ETGs show a clear build-up sequence of different structures: their disc fraction generally increases with time. The bulges in these galaxies are predominantly old and were rapidly enriched at early times, consistent with a short gas depletion time, while discs assemble later with slower, continued enrichment. Their hot inner halos are the most metal-poor and $\alpha$-enhanced components, consistent with merger origin. The disc, bulge, and hot inner stellar halo occupy explicitly different regions in the space of age-metallicity-alpha abundance. 

    \item The three least-massive ETGs exhibit a different evolutionary pathway: their cold-disc fractions decline with time, and both discs and bulges contain comparatively young populations with extended, gradual enrichment, lacking an old, rapidly formed bulge component. We suggest that late-time central star formation in these systems may be connected to their lower mass systems, but also to environmental gas redistribution during cluster infall.
\end{itemize}

These results illustrate that fitting IFU spectra in a global orbit-based framework can robustly recover chemo-dynamical substructures without some of the common pitfalls and degeneracies in traditional approaches; this may place joint constraints on in-situ growth and ex-situ assembly of different galaxy structures in nearby galaxies. We will make the code developed in this work public soon, it is available from LZ upon reasonable request at the current stage.

\begin{acknowledgement}
The research presented here is supported by the NSFC key project 12633002 (LZ), National Key R\&D Programme of China No. 2025YFF0511002 (LZ), and CAS Project for Young Scientists in Basic Research, Grant No. YSBR-062 (LZ). JF-B acknowledges financial support from the Agencia Estatal de Investigación (AEI) through the Severo Ochoa Centre of Excellence accreditation awarded to the Instituto de Astrofísica de Canarias, grant CEX2025-001609-S, funded by MICIU/AEI/10.13039/501100011033, and from grant PID2022-140869NB-I00 from the Spanish Ministry of Science and Innovation.
\end{acknowledgement}

\bibliographystyle{aa}
\bibliography{main}

\appendix
\section*{Math in the model}
\subsection{Build-up of the model}
We use \(j=1,\ldots,N_{\mathrm{bin}}\) to denote the index of spatially binned spectral components and
\(i=1,\ldots,N_{\mathrm{comp}}\) to denote the index of orbital components in the model. The spectra are sampled in discrete wavelength bins. Once
the rest-frame correction has been applied, all spectra are expressed on a discrete
grid that is uniform in logarithmic wavelength:
\begin{equation}
    x_n = x_0+n\Delta x,
    \qquad
    x \equiv \ln\lambda,
    \qquad
    n=0,\ldots,N_x-1,
    \label{eq:log_wavelength_grid}
\end{equation}
where \(N_x\) is the number of spectral pixels we used for the fitting, and \(\Delta x\) is the
constant interval.

In the orbit-superposition framework, the kinematic contribution of each orbital component \(i\) in spatial bin \(j\) is encoded as a discrete line-of-sight velocity distribution (LSD) histogram. We associate an SSP template $T_{s_i}$ with every orbital component \(i\); its total contribution to the observed spectrum is then given by convolving the LSD with the SSP.

The SSP templates are resampled onto the grid in equation~\eqref{eq:log_wavelength_grid} and are normalised to a shared reference flux scale.

The LSD is not handled as a spectrum and is therefore not log-rebinned in the same manner. Rather, it is implemented as a convolution kernel defined on the same pixel intervals: a velocity shift \(\delta v\) maps to a logarithmic-wavelength shift \(\delta x=\delta v/c\). The normalised LSD is sampled with spacing \(c\Delta x\), where $c$ denotes the speed of light.

Let \(K_{ij,\ell}\) denote the normalised LSD kernel at pixel offset
\(\ell\), where \(-H\leq\ell\leq H\) and \(H\) cover the velocity support of
the distribution. Let \(T_{s_i,n}\) denote the normalised SSP
template selected for component \(i\). The discrete convolution is
\begin{equation}
\begin{aligned}
    \left(K_{ij}\otimes T_{s_i}\right)_n
    &=
    \sum_{\ell=-H}^{H}
    K_{ij,\ell}\,T_{s_i,n-\ell} \\
\end{aligned}
\label{eq:discrete_losvd_convolution}
\end{equation}
where values outside the spectral range are set to zero:
\begin{equation}
    T_{s_i,n}=0
    \quad\text{for}\quad
    n<0\ \text{or}\ n\geq N_x,
    \qquad
    K_{ij,\ell}=0
    \quad\text{for}\quad
    |\ell|>H.
    \label{eq:convolution_zero_padding}
\end{equation}
A kernel element \(K_{ij,\ell}\) shifts the SSP by \(\ell\) logarithmic
wavelength pixels, corresponding to the velocity \(c\,\ell\Delta x\).
Equation~\eqref{eq:discrete_losvd_convolution} is a finite, non-periodic
discrete convolution.

Let \(\Phi_{ij}\) be the total flux weight of orbital component \(i\) before
normalisation of its LSD. Its contribution to the spectrum is
\begin{equation}
    C_{ij,n}
    =
    \Phi_{ij}
    \sum_{\ell=-H}^{H}
    K_{ij,\ell}\,T_{s_i,n-\ell}.
    \label{eq:component_contribution}
\end{equation}

We obtain the SSP-based spectrum in spatial bin \(j\) by summing over the contributions from all orbital components $i$. We further include a Legendre polynomial $L_{j,n}$ to describe the Low-order differences between the observed and model spectra, following the standard pPXF fitting \citep{Cappellari2006}.
We take multiplicative continuum models; thus, we have
\begin{equation}
    M_{j,n}
    =
    \left(\sum_{i=0, N_{\rm comp}} C_{ij,n} \right) L_{j,n},
    \label{eq:multiplicative_continuum}
\end{equation}
where $N_{\rm comp}$ is the total number of orbital components, although some of them may contribute zero to bin $j$

Finally, we normalised both the data ($D_{j,n}$) and the model prediction ($M_{j,n}$) such that their median flux equals unity for each spatial
bin, and we include a single global residual velocity offset \(\delta v\) between the data and the model. The residual between the normalised model prediction $\widehat{M_{j,n}}$ and the data $\widehat{D_{j,n}}$ at each spectrum j is:

\begin{equation}
    r_{j}^2
    =
    \sum_{n=0,N_x} \left[\widehat{ D_j}(x_n+\frac{\delta v}{c}) 
    -
    \widehat{M_{j,n} }\right]^2.
    \label{eq:full_residual}
\end{equation}

We sum over all the spectra 
\begin{equation}
    r^2
    =
    \sum_{j=0, N_{\rm bin}}
    w_j r_{j}^{2},
    \label{eq:full_sse}
\end{equation}
to get a global fit, where \(w_j\) is an empirical spatial-bin weight based on the relative median
flux of the spectrum $j$.

\subsection{The multiplicative continuum models}
The low-order continuum mismatch between the observed spectra and the SSP
model is represented in each spatial bin by a truncated Legendre expansion $L_{j,n}$.
We define the normalized logarithmic-wavelength coordinate
\begin{equation}
    \xi_{j,n}
    =
    \frac{2(x_n-x_{j,0})}{x_{j,1}-x_{j,0}}-1,
    \qquad
    -1\leq\xi_{j,n}\leq 1,
    \label{eq:legendre_coordinate}
\end{equation}
where \(x_{j,0}\) and \(x_{j,1}\) are the lower and upper boundaries of the
unmasked fitting window in the \(j\)-th spatial bin. The normalized coordinate
maps the fitting interval onto \([-1,1]\), so that the Legendre polynomials
remain numerically stable. Using the standard Legendre polynomials
\begin{equation}
\begin{aligned}
    P_0(\xi)&=1,\\
    P_1(\xi)&=\xi,\\
    P_2(\xi)&=\frac{1}{2}\left(3\xi^2-1\right),\\
    P_3(\xi)&=\frac{1}{2}\left(5\xi^3-3\xi\right),\\
    P_4(\xi)&=\frac{1}{8}\left(35\xi^4-30\xi^2+3\right),
\end{aligned}
\label{eq:legendre_polynomials}
\end{equation}
we truncate the expansion at degree \(d=4\), corresponding to the default
value of pPXF fitting. Taking the multiplicative continuum model, the polynomial is
normalized to unity and written as
\begin{equation}
    L_{j,n}
    =
    \sum_{m=0}^{4}q_{jm}P_m(\xi_{j,n})
    =
    1+\sum_{m=1}^{4}q_{jm}P_m(\xi_{j,n}),
    \label{eq:multiplicative_legendre}
\end{equation}
where the constant term is fixed to \(q_{j0}=1\). The multiplicative model
therefore has \(d=4\) free continuum coefficients per spatial bin,
\(q_{j1},\ldots,q_{j4}\).

\section*{Model fitting and comparison with pPXF for all galaxies}
\begin{figure*}[t]
   \includegraphics[width=11cm]{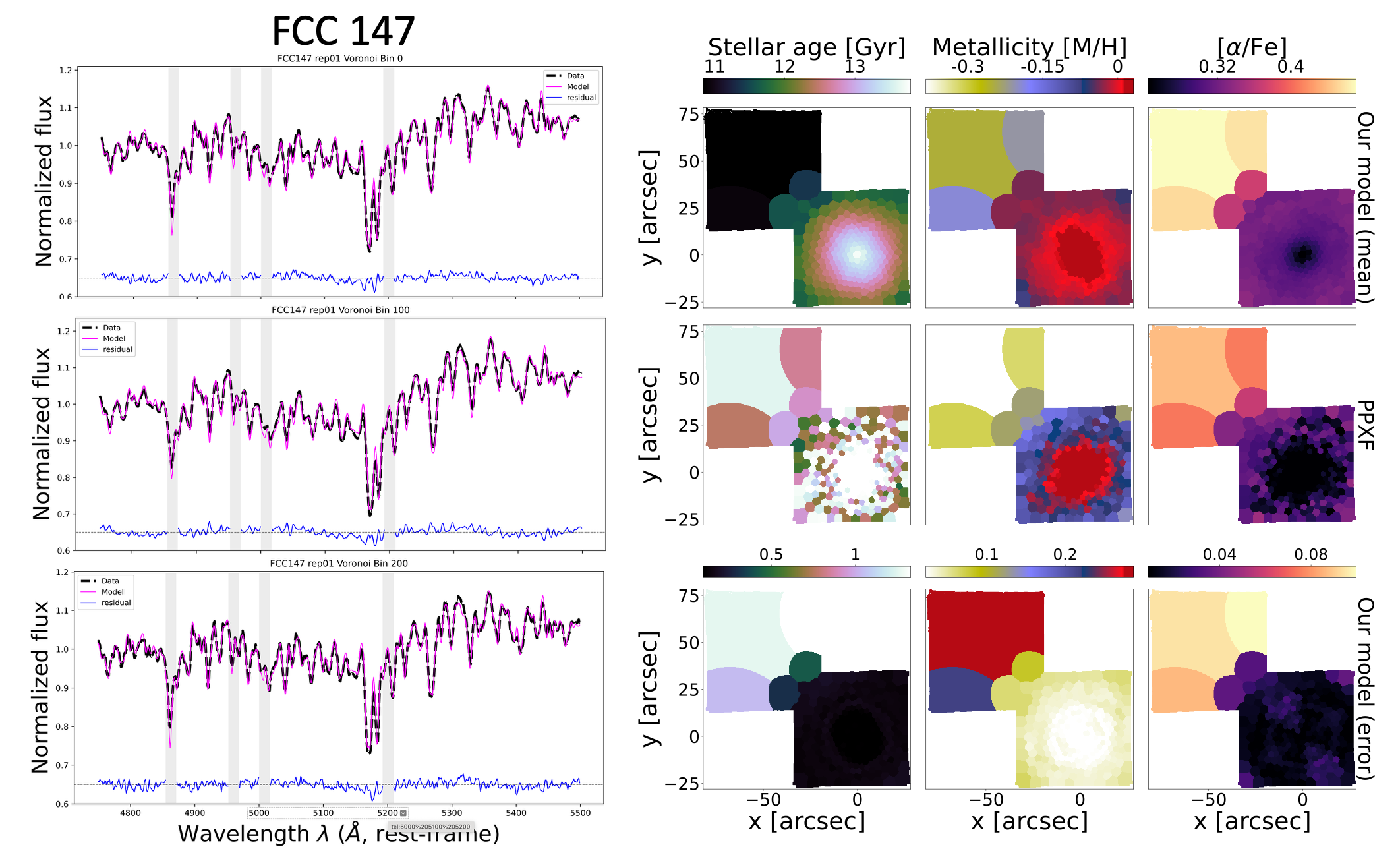}
   \caption{Similar to Fig~\ref{fig:pPXF_comp}, but for FCC147. In the left, we show spectra in randomly three positional bins fitted by our model. }
   \label{fig:FCC147}
\end{figure*}

\begin{figure*}[t]
   \includegraphics[width=12cm]{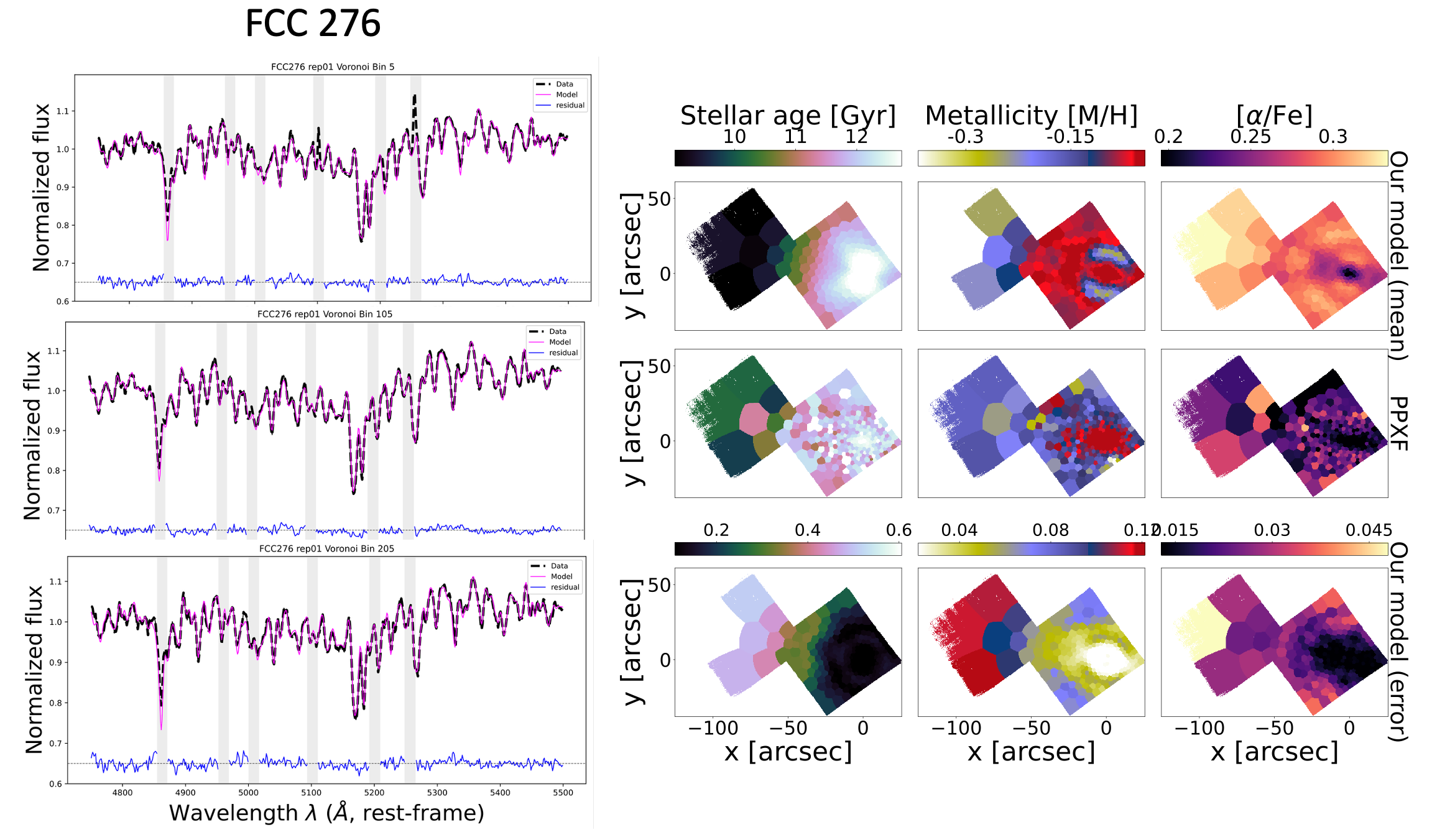}
   \caption{FCC276. }
   \label{fig:FCC276}
\end{figure*}

\begin{figure*}[t]
   \includegraphics[width=11cm]{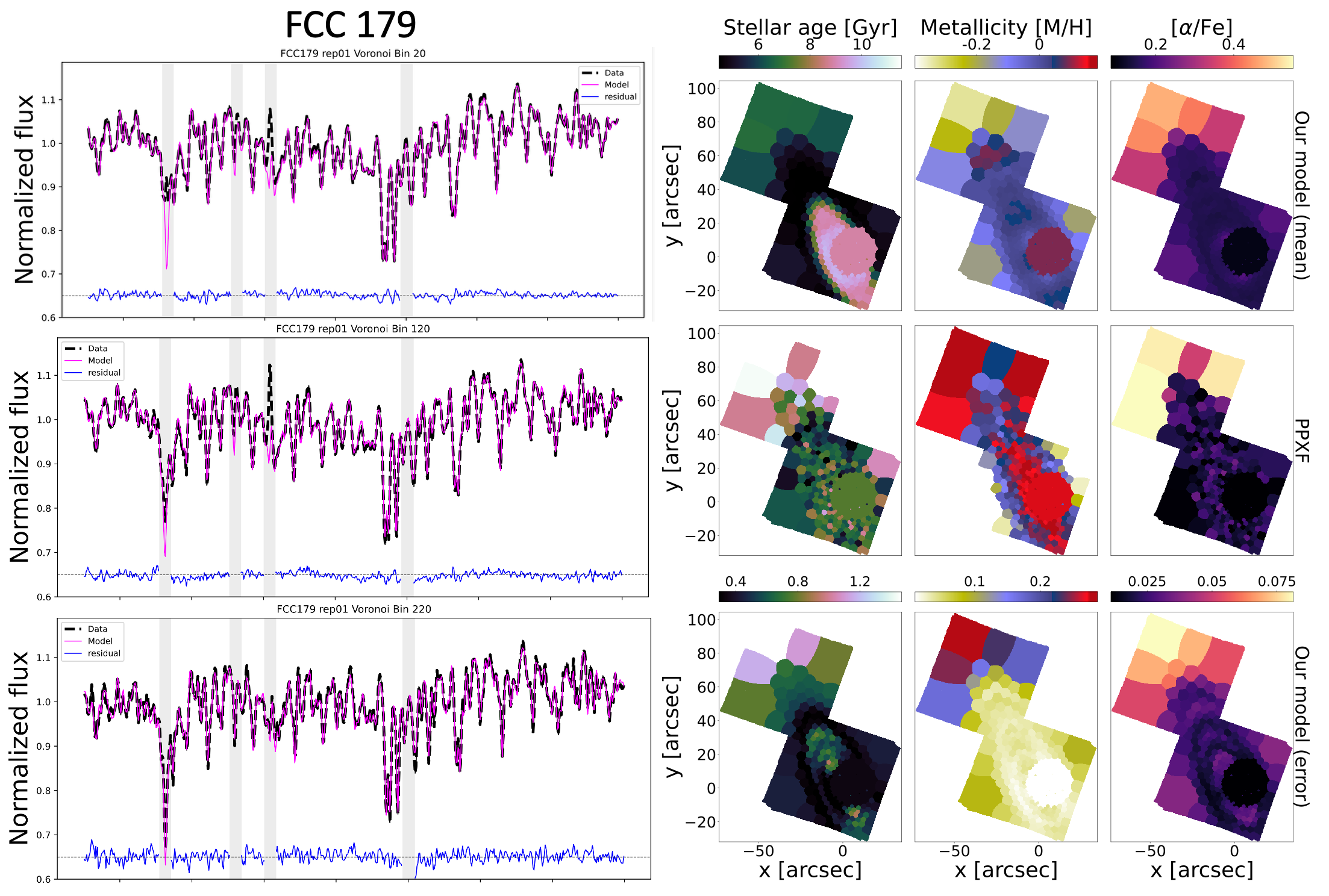}
   \caption{FCC179. The circle near the center of the galaxy is a foreground star removed. }
   \label{fig:FCC179}
\end{figure*}

\begin{figure*}[t]
   \includegraphics[width=11cm]{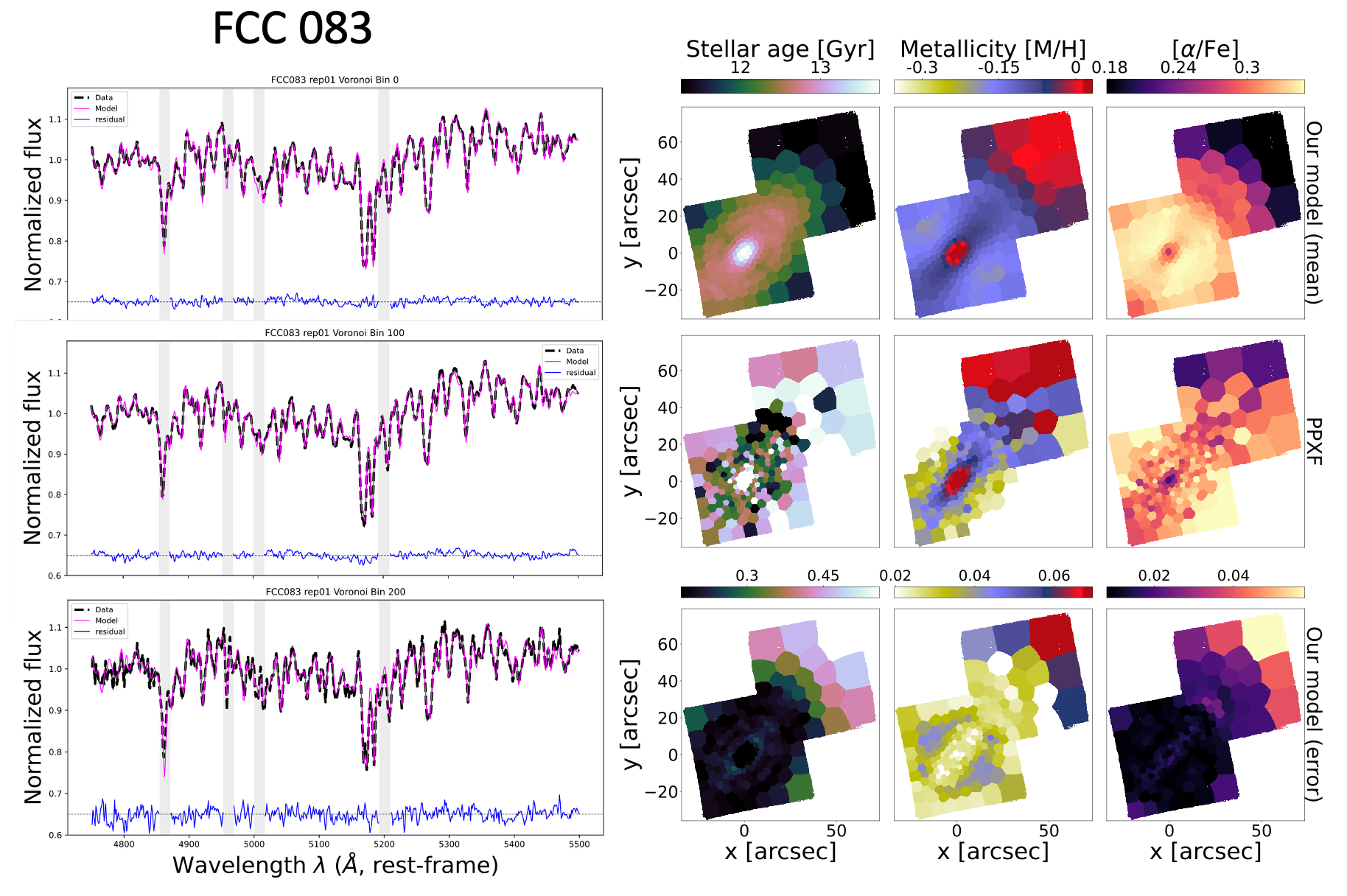}
   \caption{FCC083. The pPXF results of FCC083 was noisy, our model results are generally consistent with the pPXF, but smoother.}
   \label{fig:FCC083}
\end{figure*}

\begin{figure*}[t]
   \includegraphics[width=11cm]{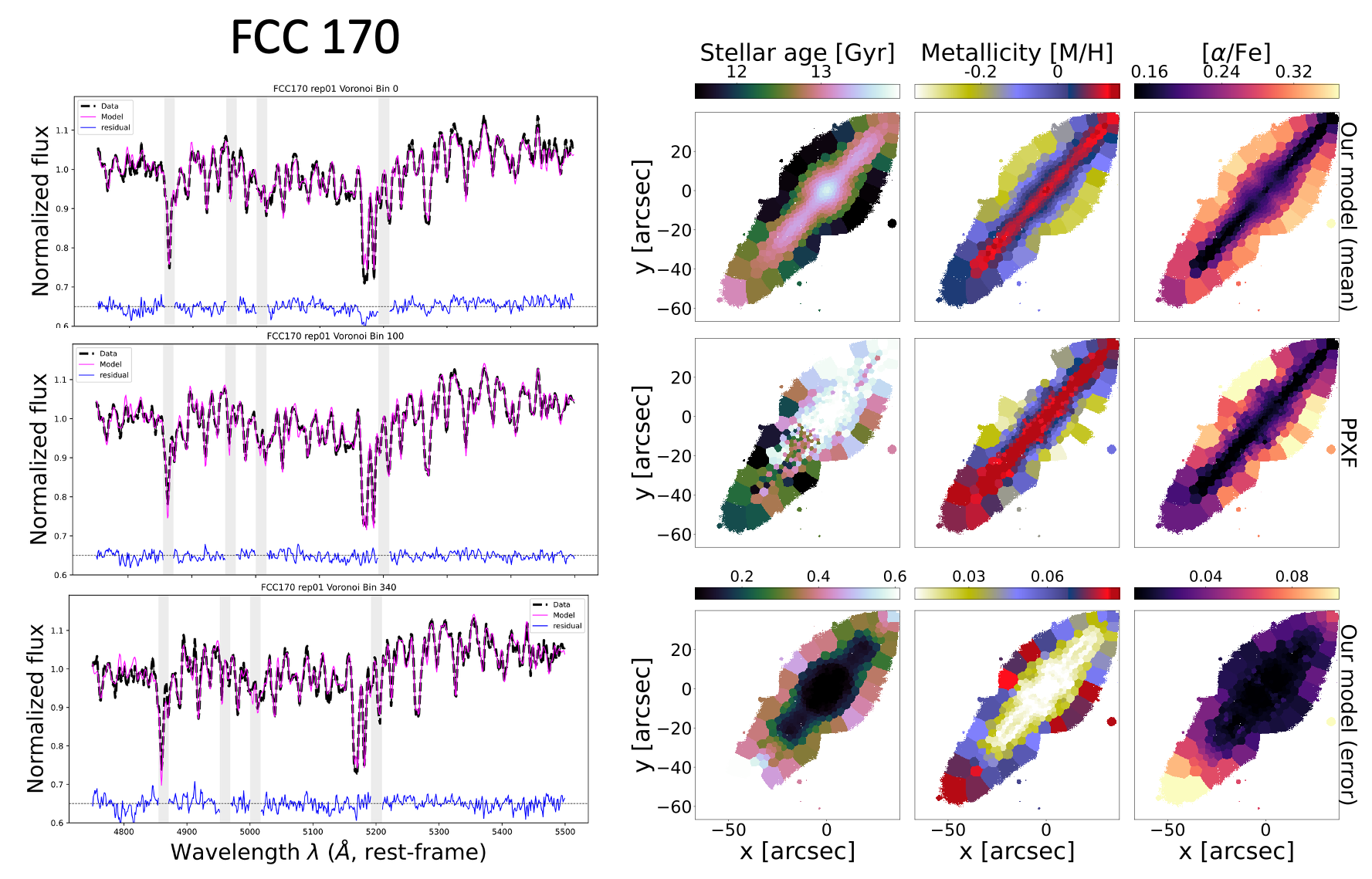}
   \caption{FCC170.}
   \label{fig:FCC170}
\end{figure*}

\begin{figure*}[t]
   \includegraphics[width=12cm]{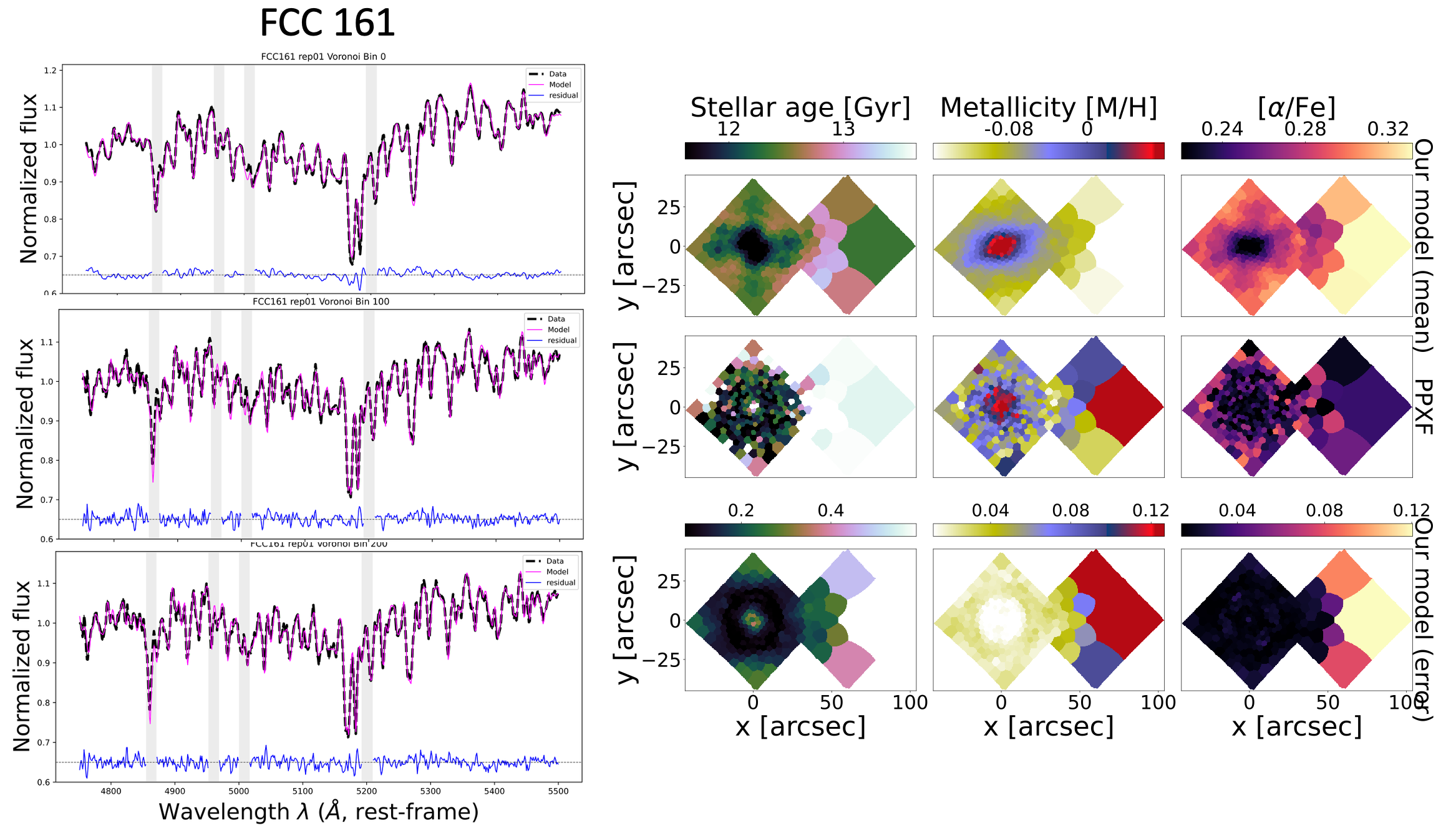}
   \caption{FCC161.}
   \label{fig:FCC161}
\end{figure*}

\begin{figure*}[t]
   \includegraphics[width=12cm]{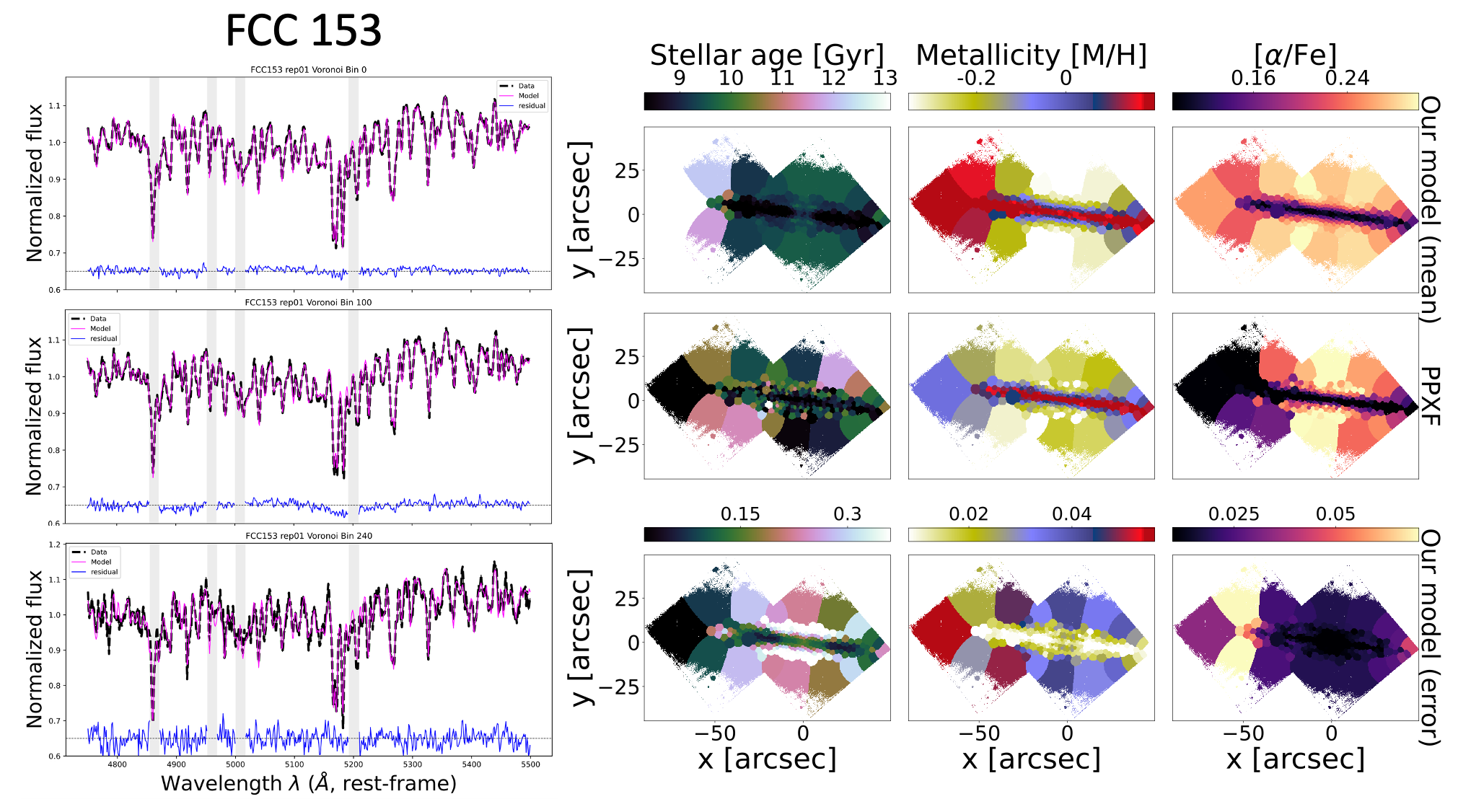}
   \caption{FCC153. FCC153 is an edge-on S0 galaxy with a relatively young, metal-rich and $\alpha$-poor disk.}
   \label{fig:FCC153}
\end{figure*}

\begin{figure*}[t]
   \includegraphics[width=11cm]{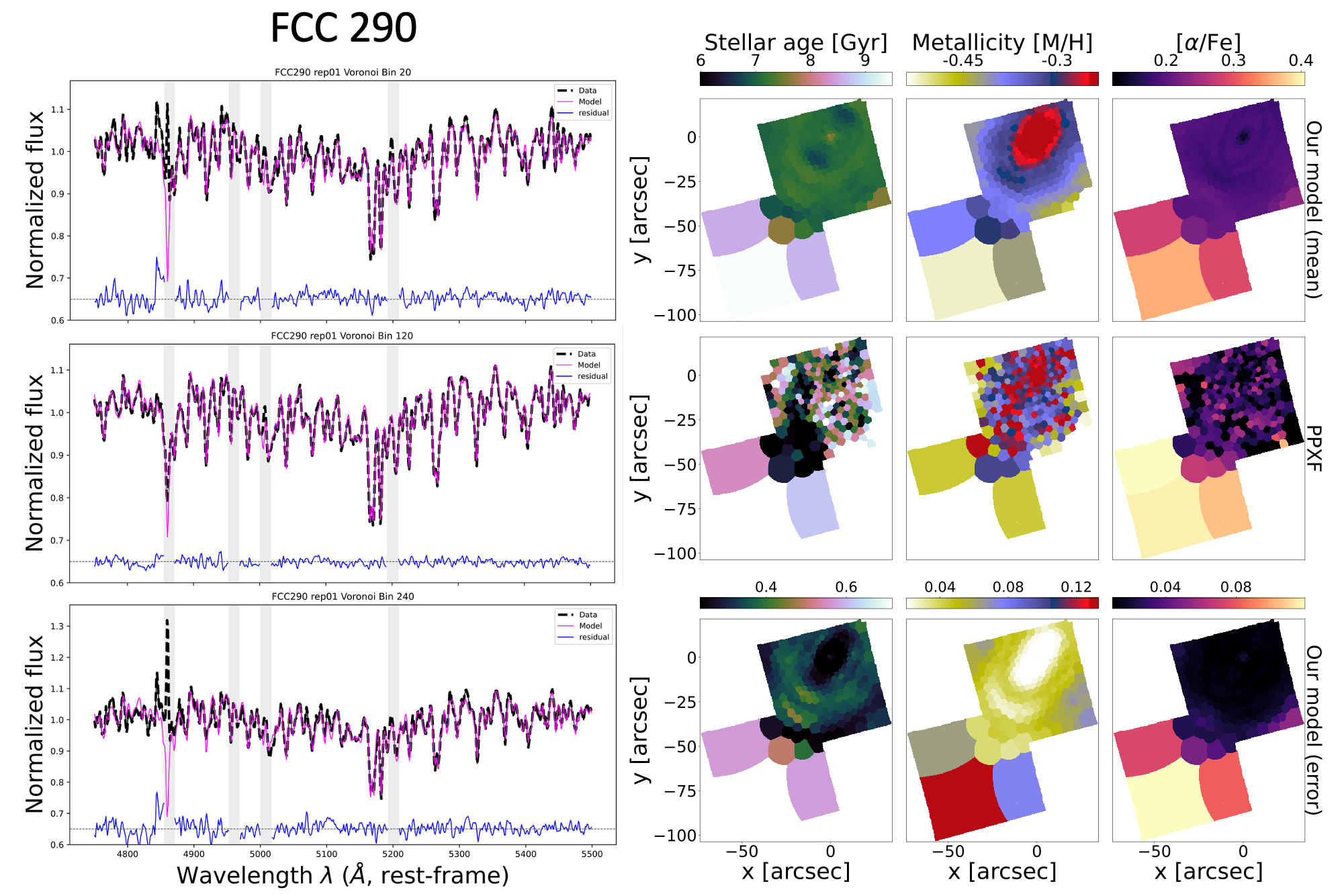}
   \caption{FCC290.}
   \label{fig:FCC290}
\end{figure*}

\begin{figure*}[t]
   \includegraphics[width=12cm]{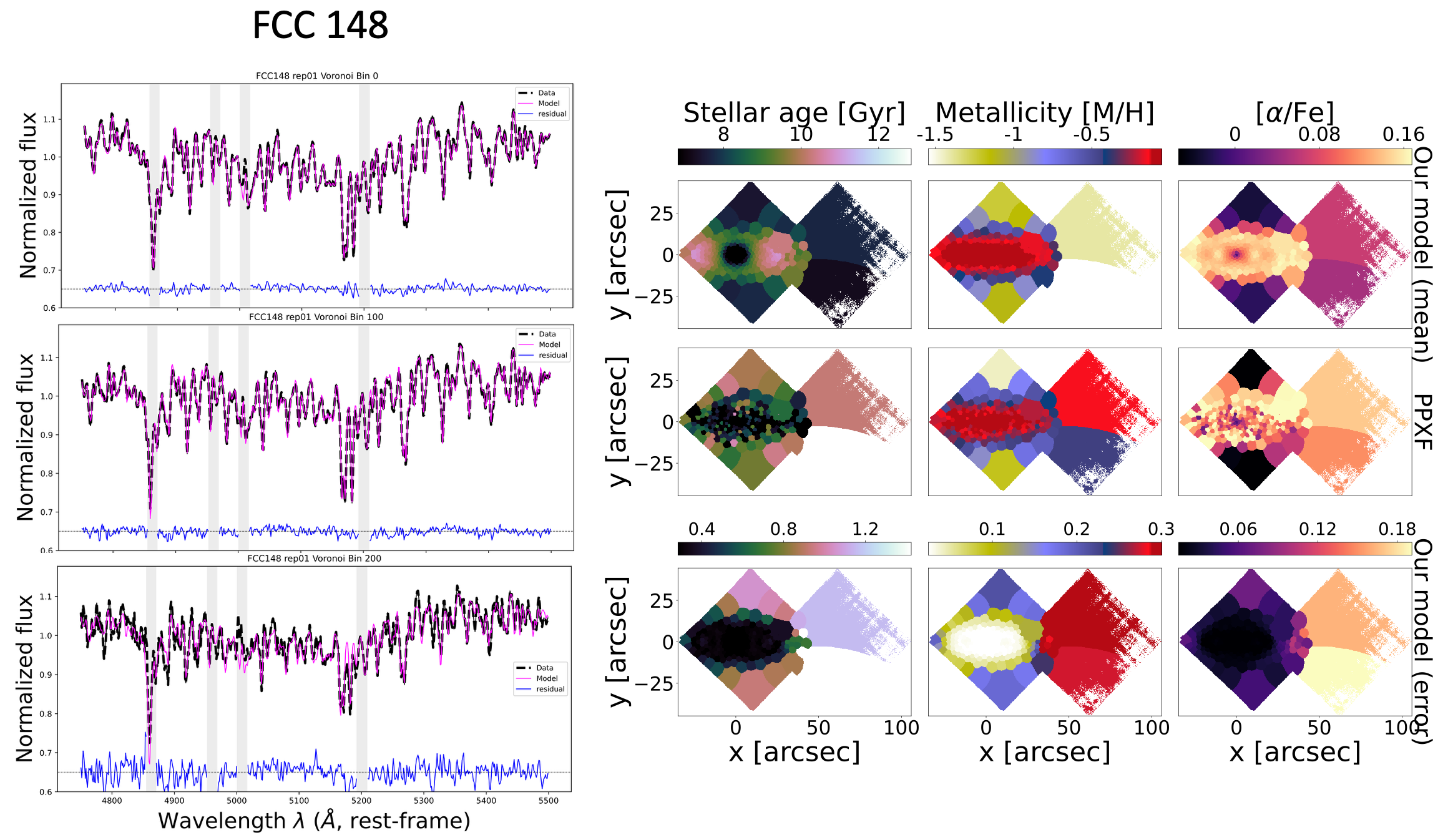}
   \caption{FCC148.}
   \label{fig:FCC148}
\end{figure*}

\begin{figure*}[t]
   \includegraphics[width=11cm]{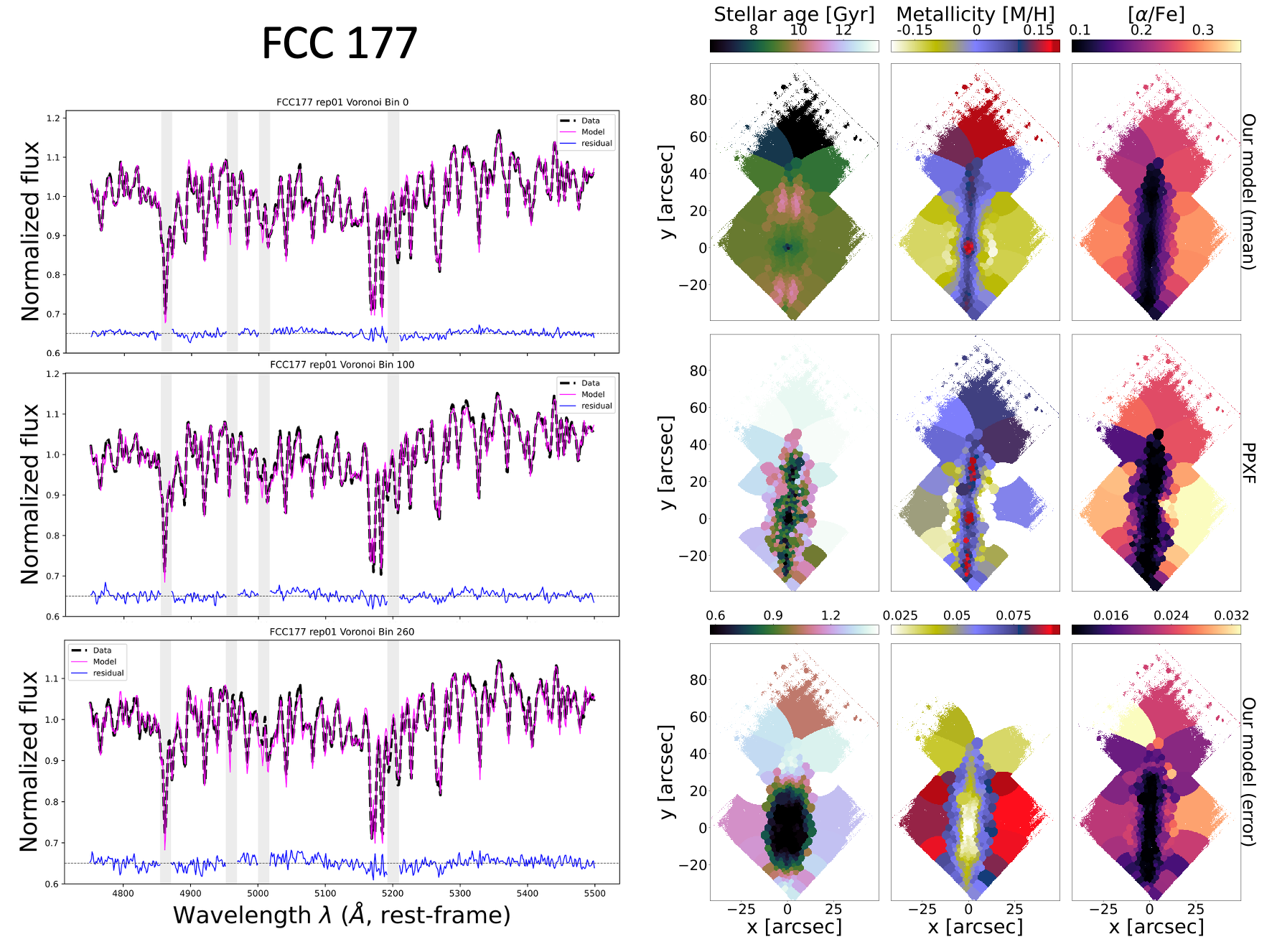}
   \caption{FCC177.}
   \label{fig:FCC177}
\end{figure*}

\begin{figure*}[t]
   \includegraphics[width=\textwidth]{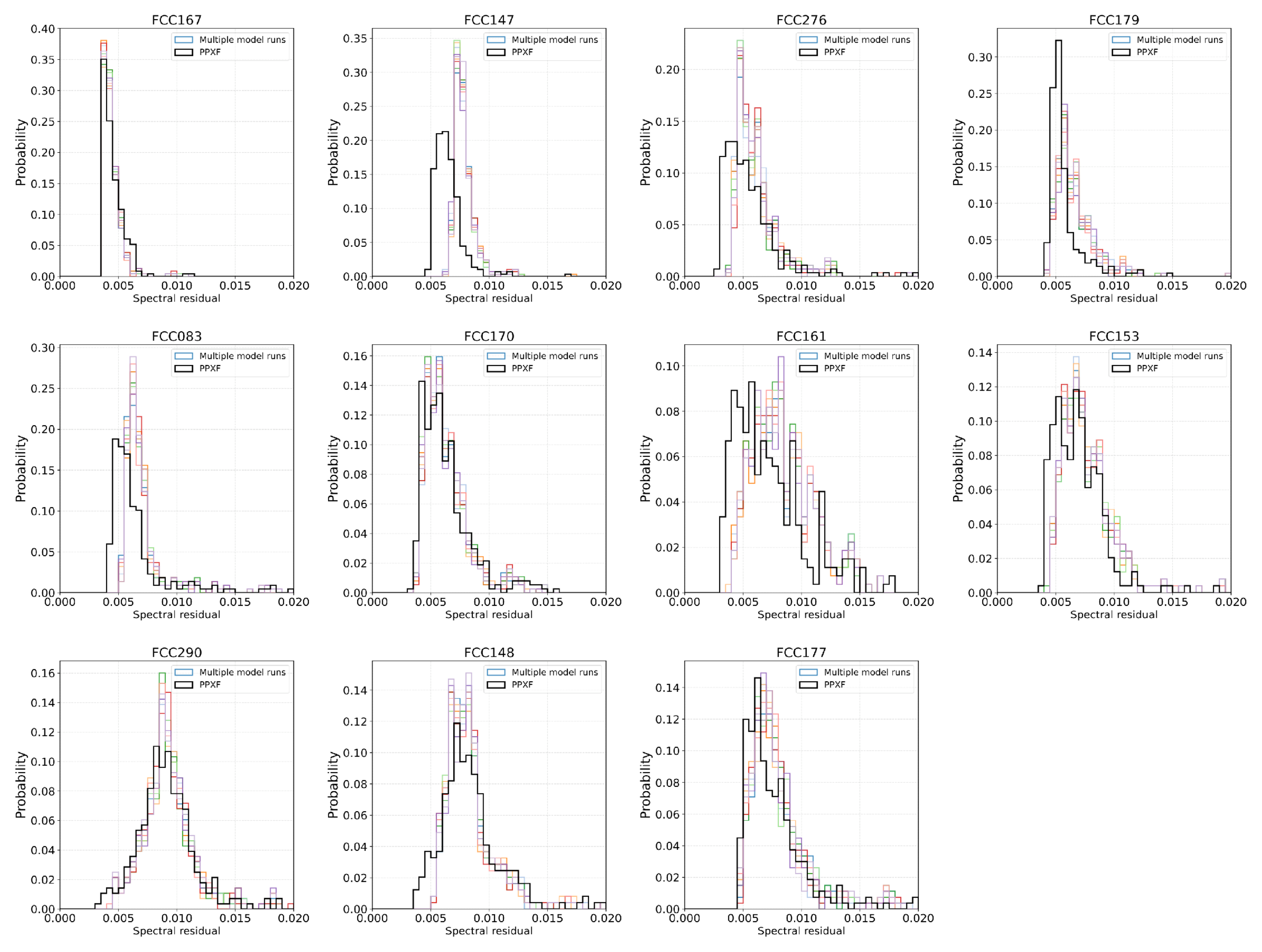}
   \caption{Same diagram as Fig.~\ref{fig:residual_comp} but for all galaxies. In each panel, the colored histograms represent the residual distributions of multiple model runs, while the black is the residuals of the standard pPXF model. }
   \label{fig:residual_all}
\end{figure*}

We include the resulting stellar age, metallicity [M/H], and alpha-abundance [$\alpha$/Fe] from POS3D and its comparison with that from pPXF for all the galaxies in Fig.~\ref{fig:FCC147} to Fig.~\ref{fig:FCC177}. We also show their residual of the spectra fitting in Fig.~\ref{fig:residual_all}.

\section*{Summation of chemical properties}
From the full spectral-fitting, we get stellar age, metallicity [M/H], and alpha-abundance [$\alpha$/Fe] for each orbital components. Because the SSP templates are logarithmically sampled, i.e., in [M/H] and [$\alpha$/Fe], we calculated the orbital weighted [M/H] and [$\alpha$/Fe] for all the orbital bundles to get the averaged metallicity and alpha-abundance for disk, bulge, and halo, as shown in Fig.~\ref{fig:age_met_alpha_4comp}.

\begin{figure*}[t]
   \includegraphics[width=\columnwidth]{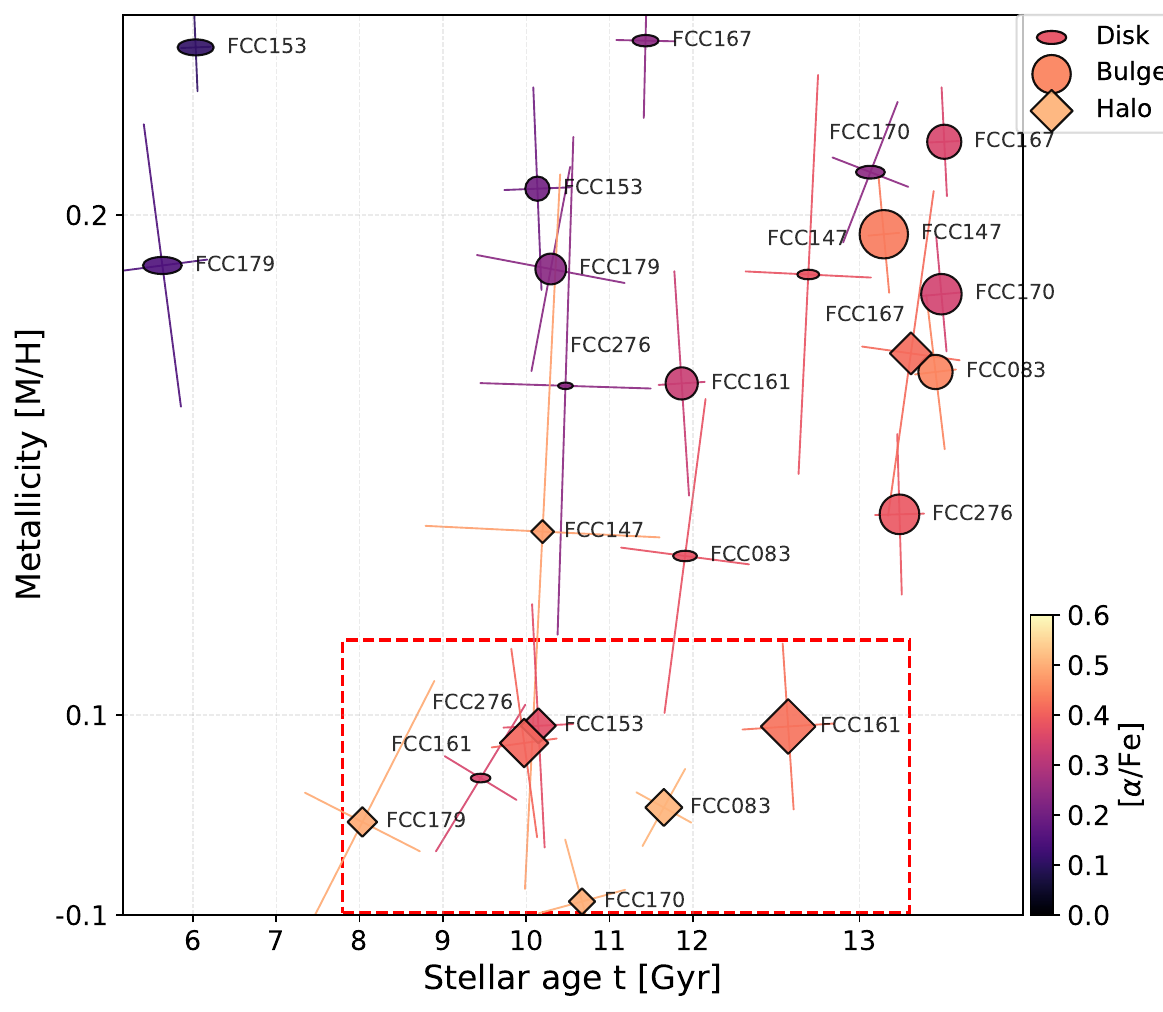}\includegraphics[width=\columnwidth]{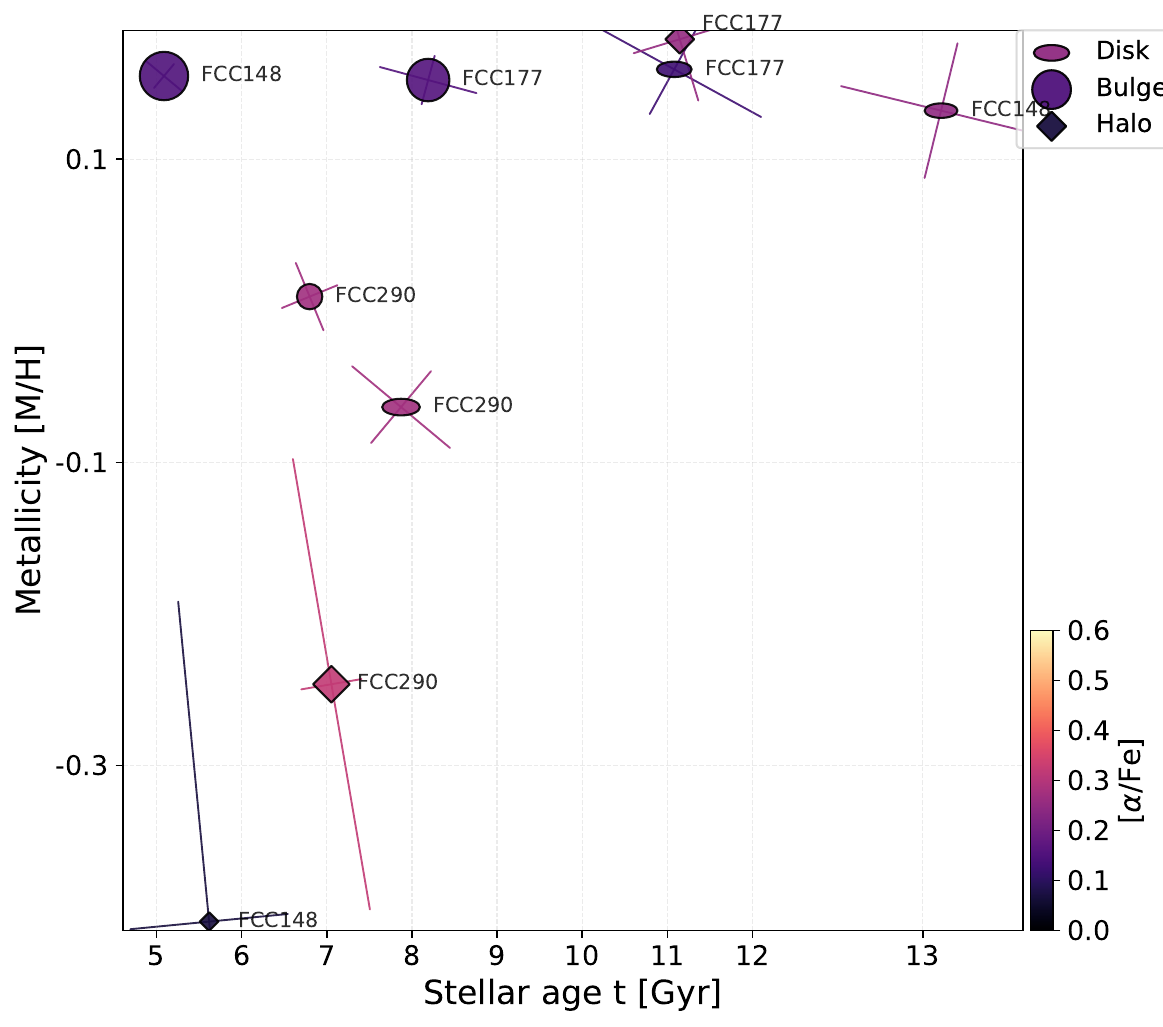}
   \caption{Similar to Fig.~\ref{fig:single_panel_group1}, but the average metallicity [M/H] and alpha abundance [$\alpha$/Fe] are calculated by adding all orbital components linearly. The relative positions of disk, bulge and halo are similar to Fig.~\ref{fig:single_panel_group1}. 
           }
   \label{fig:single_panel_group1_linear}
\end{figure*}

Alternatively, it might be more physical for us to add up linearly the metallicity. We first turn the chemical property of each orbital bundle to be $10^{[M/H]}$ and $10^{[\alpha/Fe]}$, calculated the lighted weighted values, and then turn back to logarithmical values for the averaged values of disk, bulge, and halo. In Fig.~\ref{fig:single_panel_group1_linear}, we show the result taken this option. We still have similar trend like Fig.~\ref{fig:age_met_alpha_4comp}.

\end{document}